\documentclass[10pt,twocolumn,letterpaper]{article}

\usepackage[T1]{fontenc}
\usepackage{newtxtext}
\usepackage[vvarbb]{newtxmath}
\usepackage[margin=0.75in,columnsep=0.25in]{geometry}
\usepackage{microtype}
\usepackage{cite}
\makeatletter
\def\table{\def\@floatboxreset{\reset@font\footnotesize\@setminipage}\@float{table}}
\@namedef{table*}{\def\@floatboxreset{\reset@font\footnotesize\@setminipage}\@dblfloat{table}}
\makeatother
\usepackage[font=small,labelfont=bf]{caption}
\PassOptionsToPackage{colorlinks=true,linkcolor=black,anchorcolor=black,citecolor=black,filecolor=black,menucolor=black,runcolor=black,urlcolor=black}{hyperref}

\usepackage{authblk}

\author[1,2]{Paul Houssel}
\author[3]{Omar Anser}
\author[3]{Léo Lavaur}
\author[2]{Nicolas Dejon}
\author[1]{Olivier Levillain}
\author[3]{Jérôme François}
\affil[1]{Samovar, Télécom SudParis, Institut Polytechnique de Paris, France}
\affil[2]{Orange Research, France}
\affil[3]{University of Luxembourg, Luxembourg}
\affil[ ]{\texttt{paul.houssel@telecom-sudparis.eu}, \texttt{omar.anser@uni.lu}, \texttt{leo.lavaur@uni.lu}, \texttt{nicolas.dejon@orange.com}, \texttt{olivier.levillain@telecom-sudparis.eu}, \texttt{jerome.francois@uni.lu}}
\date{}

\makeatletter
\newif\ifacmclass
\@ifclassloaded{acmart}{\acmclasstrue}{\acmclassfalse}
\newif\ifieeeclass
\@ifclassloaded{IEEEtran}{\ieeeclasstrue}{\ieeeclassfalse}
\makeatother

\providecommand{\Description}[2][]{}

\usepackage{multirow}
\usepackage{makecell}
\usepackage{pifont}
\usepackage{amsmath}
\usepackage{soul}
\usepackage{longtable}
\usepackage{stfloats}
\usepackage{subcaption}
\usepackage{tcolorbox}
\usepackage{graphicx}
\usepackage[inline,shortlabels]{enumitem}
\usepackage{tikz}
\usetikzlibrary{arrows.meta, positioning, shadows, shapes.multipart, shapes.geometric, fit, backgrounds, decorations.pathreplacing}
\usepackage{xspace}
\usepackage{pgf}
\usepackage{mdframed}
\usepackage{algorithm}
\usepackage{algpseudocode}
\usepackage{placeins}
\usepackage{xargs}
\usepackage{booktabs}
\usepackage[table,dvipsnames]{xcolor} 
\usepackage{hyperref} 

\newcommand{\cmark}{\ding{108}}%
\newcommand{\cmarkg}{\ding{51}}%
\newcommand{\cross}{\ding{53}}%
\newlength{\covradius}
\newsavebox{\covfullbox}\newsavebox{\covpartbox}\newsavebox{\covnonebox}
\sbox{\covfullbox}{\tikz[baseline=-0.5ex]{\fill (0,0) circle (0.62ex);}}
\sbox{\covpartbox}{\tikz[baseline=-0.5ex]{\draw[line width=0.3pt] (0,0) circle (0.62ex); \fill (0,0) -- ++(0,0.62ex) arc (90:-90:0.62ex) -- cycle;}}
\sbox{\covnonebox}{\tikz[baseline=-0.5ex]{\draw[line width=0.3pt] (0,0) circle (0.62ex);}}
\newcommand{\covfull}{\usebox{\covfullbox}}
\newcommand{\covpart}{\usebox{\covpartbox}}
\newcommand{\covnone}{\usebox{\covnonebox}}
\newcommand{\moon}[1]{\tikz[baseline=-0.5ex]{\draw[line width=0.3pt] (0,0) circle (\covradius); \fill (0,0) -- (90:\covradius) arc (90:{90-3.6*#1}:\covradius) -- cycle;}}
\definecolor{niceRed}{RGB}{180, 50, 50}
\definecolor{captBlue}{RGB}{187, 204, 238}   
\definecolor{storeYellow}{RGB}{238, 238, 187} 
\definecolor{hdrGrey}{RGB}{221, 221, 221}     

\newcommand{\RQ}[1]{\textbf{RQ\textsubscript{#1}}}

\newtcolorbox{rqanswerbox}[1]{
  colback=black!5!white,
  colframe=black!40!white,
  boxrule=0.4pt,
  arc=2pt,
  left=6pt, right=6pt, top=4pt, bottom=4pt,
  before upper={\RQ{#1}:\quad},
}
\newenvironment{rqanswer}[1]{%
  \begin{rqanswerbox}{#1}%
  }{%
  \end{rqanswerbox}%
}
\tcbuselibrary{skins}

\newtcolorbox{rqtentativebox}[1]{
  enhanced,
  colback=white,
  frame hidden,
  boxrule=0pt,
  borderline={0.4pt}{0pt}{black!40!white, dashed},
  arc=2pt,
  left=6pt, right=6pt, top=4pt, bottom=4pt,
  before upper={\RQ{#1}~(partial):\quad},
}
\newenvironment{rqtentative}[1]{%
  \begin{rqtentativebox}{#1}%
  }{%
  \end{rqtentativebox}%
}
\newtcolorbox{rqtentativesharedbox}[2]{
  enhanced,
  colback=white,
  frame hidden,
  boxrule=0pt,
  borderline={0.4pt}{0pt}{black!40!white, dashed},
  arc=2pt,
  left=6pt, right=6pt, top=4pt, bottom=4pt,
  before upper={\RQ{#1} \& \RQ{#2}~(partial):\quad},
}

\definecolor{camflowcolor}{HTML}{1F77B4}
\definecolor{provbpfcolor}{HTML}{FF7F0E}
\definecolor{recapcolor}{HTML}{2CA02C}
\definecolor{conprovcolor}{HTML}{D62728}

\newcommand{\toolmarkerfill}[3]{%
  \tikz[baseline=-0.6ex]\node[
    draw=#1,
    fill=#3,
    shape=#2,
    minimum size=0.9ex,
    inner sep=0pt
  ] {};%
}
\newcommand{\toolmarker}[2]{\toolmarkerfill{#1}{#2}{#1}}
\newcommand{\toolmarkerempty}[2]{\toolmarkerfill{#1}{#2}{none}}

\newcommand{\recap}{%
  \toolmarker{recapcolor}{regular polygon, regular polygon sides=3}\,R\textsc{ecap}\xspace%
}
\newcommand{\recapssv}{%
  \toolmarker{recapcolor}{regular polygon, regular polygon sides=3}\,R\textsc{ecap}-SSV\xspace%
}

\newcommand{\recapextendedmarker}{%
  \toolmarker{recapcolor}{regular polygon, regular polygon sides=3, shape border rotate=180}%
}
\newcommand{\recapesvmarker}{%
  \tikz[baseline=-0.6ex]{%
    \fill[recapcolor] (-0.55ex,-0.185ex) rectangle (0.55ex,0.185ex);%
    \fill[recapcolor] (-0.185ex,-0.55ex) rectangle (0.185ex,0.55ex);%
  }%
}
\newcommand{\recapextended}{%
  \recapextendedmarker\,R\textsc{ecap}-Ext\xspace%
}
\newcommand{\recapesv}{%
  \recapesvmarker\,R\textsc{ecap}-ESV\xspace%
}
\newcommand{\recappoimarker}{%
  \toolmarker{recapcolor}{star, star points=5, star point ratio=2.25}%
}
\newcommand{\recappoi}{%
  \recappoimarker\,R\textsc{ecap}-POI\xspace%
}

\newcommand{\provbpf}{%
  \toolmarker{provbpfcolor}{rectangle}\,\textsc{ProvBPF}\xspace%
}

\newcommand{\conprov}{%
  \toolmarker{conprovcolor}{diamond}%
  \,\textsc{ConProv}\xspace%
}

\newcommand{\camflow}{%
  \toolmarker{camflowcolor}{circle}\,\textsc{CamFlow}\xspace%
}

\newcommand{\provbpfpatched}{%
  \toolmarkerempty{provbpfcolor}{rectangle}\,\textsc{ProvBPF}\xspace%
}

\newcommand{\conprovpatched}{%
  \toolmarkerempty{conprovcolor}{diamond}\,\textsc{ConProv}\xspace%
}

\newcommand{\camflowpatched}{%
  \toolmarkerempty{camflowcolor}{circle}\,\textsc{CamFlow}\xspace%
}

\newcommand{\nametool}{R\textsc{ecap}\xspace}
\newcommand{\exthook}[1]{\underline{#1}}
\newcommand{\nametoolTRACE}{T\textsc{race}\xspace}
\newcommand{\nametoolCLARION}{C\textsc{larion}\xspace}
\newcommand{\nametoolSPADE}{S\textsc{pade}\xspace}
\newcommand{\nametoolWINNOWER}{W\textsc{innower}\xspace}

\makeatletter
\newcommand{\custompar}[1]{%
  \if@noskipsec\leavevmode\fi \par
  \def\@svsechd{\textit{\textbf{#1.}}}%
  \@xsect{-1em}%
}
\makeatother

\begin{document}

\title{Rethinking Capture for Security-Oriented Provenance}

\ifacmclass\else\maketitle\fi

\begin{abstract}
  Provenance supports security monitoring and forensics by capturing causal relationships between system objects and representing them as provenance graphs.
On Linux, eBPF has become the preferred capture means for provenance, but key design decisions for security-oriented capture remain unsettled: i)~where to capture in the kernel execution flow; ii)~what kernel hooks to instrument; and iii)~how to model objects as graph nodes.
We analyze how these choices affect the portability, robustness, performance, and downstream usability of capture systems.
We find recurring pitfalls in existing systems, such as unsound graphs due to incomplete node attributes, dangling edges, or kernel objects that cannot be uniquely identified without a patched kernel.
From these findings, we derive recommendations for robustly capturing sound and concise graphs: i)~capture at the Linux Security Module (LSM) interface, immune to TOCTOU attacks; ii)~instrument a curated set of LSM hooks tailored to intrusion detection and forensics; and iii)~version objects only on modification and identify them uniquely via an atomic UUID counter.
We implement and empirically validate them in \nametool, a configurable LSM-based reference implementation instrumenting 43 LSM hooks.
Against state-of-the-art baselines, our recommended design yields sound and $11$--$20\times$ more concise graphs and improves performance by $7.6$--$13\times$ for intrusion detection and by $4\times$ for signature-based forensics, while reducing data loss and imposing similar or lower overhead.
We release \nametool and a dataset of graphs captured by its variants and the compared systems in benign and malicious scenarios.
\end{abstract}

\ifacmclass\maketitle\fi

\section{Introduction}

Provenance provides a record of how subjects allocate and use objects~\cite{carata_primer_2014}, forming a graph whose nodes represent system objects and edges causal relationships (e.g., a process opening a file).
Unlike linear logs, where detection matches signatures against event sequences, graphs capture relational patterns across time and objects, and let events from different sources (e.g., hosts) merge without losing ordering. 
We focus on two security use cases of provenance graphs: i)~threat detection, where Provenance-based Intrusion Detection Systems (PIDSs) learn benign behavior to identify attacks~\cite{bilot2025sometimes}, and ii)~forensics, where analysts query graphs post-mortem~\cite{pasquier_runtime_2018}.

\textit{Capture systems} (abbreviated \textit{systems} hereafter) capture the provenance of a whole host by observing kernel activity. Since the kernel mediates every recorded interaction, this yields a complete view independent of the OS distribution and deployed applications.
Many \textit{systems}~\cite{irshad_trace_2021,sekar_eaudit_2024,chen_clarion_2021,alastor,artisan,winseal,hassan_towards_2018,pasquier_practical_2017,lim_secure_2021,deng_conprov_2024} target Linux servers, as Linux is open source and runs 64\% of servers in 2026~\cite{fbi2026serverOS,w3techs2026os}.

Nonetheless, provenance remains difficult to deploy in production: graphs grow rapidly, inflating runtime overhead, shortening log retention, and complicating analysis~\cite{houssel2026study}.
More critically, existing \textit{systems} disagree on three key design choices we cast as research questions (RQs).
\RQ{1}: Where in the kernel execution flow (the capture location) shall provenance be captured? \textit{Systems} instrument system calls (syscalls) at the user-kernel interface, or the deeper Linux Security Module (LSM) interface, initially designed for Mandatory Access Control (MAC)~\cite{smalley_implementing_2001} but also usable for observability.
\RQ{2}: What shall be captured?
\textit{Systems} instrument different sets of kernel interfaces (the \textit{capture model}), mostly without justification, leaving what it should contain unclear.
\RQ{3}: How shall captured objects be represented to generate sound and concise graphs? There is no consensus on graph cycles, and some \textit{systems} conflate objects or emit incomplete nodes.

To answer these RQs, we make four contributions.
\begin{enumerate*}[\bfseries(1)]
\item We study existing \textit{systems} under these design choices (\S~\ref{sec:motivation}) and show that some fall short on portability (e.g., requiring patched kernels or recent eBPF features), soundness (graphs that conflate objects, leave nodes incomplete, or reference undefined ones), and robustness (availability and integrity threats).
While reproducing them, we find and report two bugs, one preventing long runs and one causing data loss.

\item  We synthesize our findings in \nametool (\S~\ref{sec:recap}), a configurable reference implementation for LSM-based \textit{capture systems} with a security-focused \textit{capture model} of 43 curated LSM hooks, all available in mainline Linux.
Whereas existing \textit{systems} rely on custom kernels or volatile attributes to identify objects, we identify them uniquely via eBPF object-local storage and emit them only once complete, yielding sound graphs on unpatched kernels.



\item We evaluate all \textit{systems} on capture performance (\S~\ref{sec:evaluation}) and the usability of their graphs (\S~\ref{sec:eval_sec}).
\nametool runs on unpatched kernels, loses less data, and yields concise graphs far more efficient for the use cases we evaluate.
An ablation study (\S~\ref{sec:ablation}) varying \nametool's configuration answers \RQ{2--3}, with insights on how to configure \textit{capture systems} for each downstream task.

\item We open-source \nametool and a graph dataset of 12 benign scenarios and 21 CVE exploits captured by it, its variants, and three other \textit{systems} (see Appendix~\ref{sec:open_science}).
\end{enumerate*}

\section{Related Work}
\label{sec:related_work}
While some \textit{systems} capture kernel activity from user space~\cite{alastor,artisan}, in-kernel capture lowers tampering risks, minimizes context switches, and offers full visibility~\cite{houssel2026study}.

From the Linux kernel, provenance can be captured with different capture means, each exposing different interfaces to instrument.
Built-in means such as \texttt{ftrace}~\cite{noauthor_ftrace_2008} offer little control over the \textit{capture model}.
The kernel can instead be extended with kernel modules, custom LSMs (not in the kernel sources), or eBPF programs, which attach to kernel functions or predefined interfaces such as tracepoints and LSM hooks.
The first two execute arbitrary code, risking kernel panics and memory corruption, and must be recompiled per kernel version (custom LSMs need a full kernel rebuild, as they cannot be loaded as modules).
eBPF programs, by contrast, are verified for termination, memory safety, and type correctness~\cite{vishwanathan_verifying_2023,gbadamosi_ebpf_2024}, and can run across kernel versions without recompilation. This made eBPF the de facto capture means of recent provenance work.

We further distinguish \textit{systems} by their capture location: \textit{syscall-based systems} at the user-kernel interface, \textit{LSM-based systems} at the LSM interface.
Some complement these locations with tracepoints (static instrumentation points for kernel debugging and profiling) or Netfilter hooks (on network packets).

\begin{figure}[ht!]
\centering
\resizebox{\columnwidth}{!}{%
\begin{tikzpicture}[
font=\LARGE,
box/.style={draw, semithick, rounded corners=1pt, align=center,
inner xsep=2.2mm, inner ysep=1.6mm, minimum height=9mm, minimum width=14mm, fill=white},
lsmbox/.style={box, minimum width=18mm},
capt/.style={box, fill=captBlue},
arr/.style={-{Stealth[length=2.2mm]}, semithick},
elabel/.style={font=\Large, align=center, fill=white, inner sep=1pt},
flowlabel/.style={elabel, fill=none, above=5.8mm},
note/.style={font=\Large\bfseries, align=center},
]
\node[capt] (sys) at (0, 0) {syscall\\(e.g., \texttt{open})};
\node[box, right=7mm of sys] (checks) {error \&\\DAC checks};
\node[lsmbox, right=8mm of checks, xshift=2.4mm, yshift=-2.4mm, text opacity=0] (lsmb) {other\\LSMs};
\node[lsmbox, right=8mm of checks, xshift=1.2mm, yshift=-1.2mm, text opacity=0] (lsma) {other\\LSMs};
\node[lsmbox, right=8mm of checks] (lsm) {other\\LSMs};
\node[capt, right=11mm of lsm] (bpf) {capture\\LSM};
\node[box, right=18mm of bpf] (obj) {object\\access};
\coordinate (grptop) at ([yshift=4mm]lsm.north);
\node[draw, semithick, rounded corners=1pt, inner xsep=1.5mm, inner ysep=1.5mm,
fit=(lsm)(lsmb)(bpf)(grptop)] (lsmgroup) {};
\node[font=\Large, inner sep=1pt, anchor=south] at ([yshift=1.5mm]lsmgroup.north)
{LSM interface (e.g., \texttt{file\_open})};
\node[box] (libc) at (0, 3.05) {user-space call\\(e.g., libc \texttt{open})};
\node[box, right=13mm of libc] (proc) {user-space\\process};
\draw[dashed, thick, black!60] (-1.8, 1.9) -- (obj.east |- 0,1.9);
\node[font=\Large\itshape, black!60, anchor=south east] at (obj.east |- 0,1.92) {user space};
\node[font=\Large\itshape, black!60, anchor=north east] at (obj.east |- 0,1.85) {kernel space};
\draw[arr] ([yshift=2mm]libc.east) -- ([yshift=2mm]proc.west);
\draw[arr] ([yshift=-2mm]proc.west) -- ([yshift=-2mm]libc.east);
\draw[arr] ([xshift=-3mm]libc.south) -- ([xshift=-3mm]sys.north);
\draw[arr] ([xshift=3mm]sys.north) -- ([xshift=3mm]libc.south)
node[elabel, midway, below=5pt, xshift=3.5mm] {return};
\draw[arr] (sys) -- (checks);
\draw[arr] (checks) -- (lsm);
\draw[arr] (lsm) -- (bpf) node[elabel, fill=none, midway, above=4.6mm] {allow};
\draw[arr] (bpf) -- (obj) node[flowlabel, midway, xshift=1mm, yshift=-4mm] {always\\allow};
\draw[arr, dashed] (lsmb.south) .. controls +(270:0.6) and +(315:0.6) .. (sys.south east)
node[elabel, fill=none, pos=0.5, above=0pt] {deny};
\node[note, anchor=north] at (sys |- 0,-1.12)
{\textit{syscall-based systems} capture};
\node[note, anchor=north] at (bpf |- 0,-1.12)
{\textit{LSM-based systems} capture};
\end{tikzpicture}}
\caption{Capture locations (blue) in the kernel flow.
Stacked LSMs run in sequence; each may deny the operation, except the \textit{capture LSM}, which only traces and always allows it.}
\Description{Flow diagram of a syscall through the kernel. A user-space process calls libc open, which issues the open syscall. The kernel runs error and DAC checks, then the LSM interface (e.g., file_open): stacked LSMs run in turn, each able to deny the call, then the \textit{capture LSM}, which always allows it, before the object is accessed.
\textit{Syscall-based systems} capture at the syscall, \textit{LSM-based systems} at the \textit{capture LSM}; both are highlighted in blue.}
\label{fig:lsm_depth}
\end{figure}
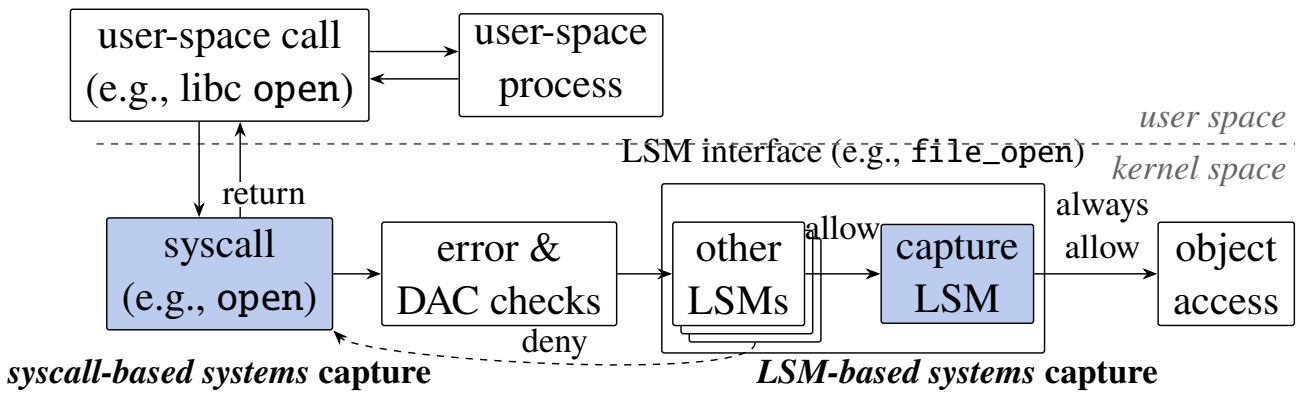

Capturing at the LSM interface requires a \textit{capture LSM}: either an eBPF program attached to BPF LSM (a minor LSM that coexists with major ones such as SELinux) or a custom LSM that must be compiled into the kernel.
LSMs run in sequence at each hook, allowing or denying operations; the \textit{capture LSM} runs last and always allows them (Fig.~\ref{fig:lsm_depth}). It thus misses operations denied by the kernel or another LSM, which may indicate a failed attack step. Provenance, however, models only what actually happened.

Among \textit{LSM-based systems}, \camflow~\cite{pasquier_practical_2017} is a custom LSM that covers all information flows by patching the kernel with hooks absent from mainline.
As no LSM hook covers outgoing packets at the packet layer (only at the message layer), it additionally uses a Netfilter hook.
For containerized environments, \provbpf~\cite{lim_secure_2021} patches the kernel with a new eBPF LSM attachment type, triggering only for specific containers (cgroups), and with object-local storage for additional kernel objects to identify them uniquely.
\conprov~\cite{deng_conprov_2024} models container activity more accurately, resolving absolute file paths and capturing richer security context such as capability usage.
It complements the LSM hooks with the \texttt{execve}, \texttt{mount}, and \texttt{openat} syscalls and a tracepoint on process cloning, events LSM hooks already cover.

Among \textit{syscall-based systems}, eAudit~\cite{sekar_eaudit_2024} uses eBPF to trace syscalls, focusing on data loss under load and log tampering.
WinSeal~\cite{winseal} hardens eAudit against tampering, but as it reuses eAudit's \textit{capture model} and capture-layer implementation, we do not consider it in our study.
\nametoolCLARION~\cite{chen_clarion_2021}, \nametoolWINNOWER~\cite{hassan_towards_2018}, and \nametoolTRACE~\cite{irshad_trace_2021} instead rely on auditd to trace syscalls.
Though widely available, auditd was designed for debugging rather than continuous provenance capture, raising portability and efficiency challenges~\cite{houssel2026study}.

\S~\ref{sec:motivation} shows where these \textit{systems} fall short for security use cases.

\section{Preliminary Study}
\label{sec:motivation}

\subsection{\texorpdfstring{\RQ{1}}{RQ1}: Where shall provenance be captured?}
\label{sec:rq1}

\subsubsection{Robustness and Abstraction}
Prior work~\cite{houssel2026study} compared provenance capture means and locations, and concluded that eBPF programs attached to LSM hooks are the best fit.
In particular, it showed that LSM hooks, unlike syscalls, resist time-of-check to time-of-use (TOCTOU) race condition attacks~\cite{watson_exploiting_2007}.
These exploit the window between the \textit{time of check}, when a tracer dereferences a user-space pointer, and the \textit{time of use}, when the kernel dereferences it again.
This window can be artificially extended~\cite{guo_trace_2022,guo_phantom_2021}, letting an attacker modify user-space memory so the tracer records a benign value while the kernel consumes a malicious one. This flaw affects a large share of syscalls. Deeper in the execution flow (Fig.~\ref{fig:lsm_depth}), LSM hooks only see arguments already copied into the kernel and are thus immune.
This depth also provides a better abstraction level: a syscall is only one of several ways to cause a provenance event, whereas an LSM hook fires on the event itself (e.g., \texttt{file\_open} fires on every file opening, whether caused by \texttt{open}, \texttt{openat}, \texttt{openat2}, or \texttt{creat}).
i)~\textit{Syscall-based systems} must instrument a syscall's entry, to parse the arguments that determine which events it causes, and its exit, to learn whether it succeeded, which adds overhead~\cite{houssel2026study,craun2025pairwise}.
An LSM hook requires neither: with the \textit{capture LSM} last in the LSM chain, it fires only once the kernel's checks and every other LSM have allowed the operation, so a single attachment suffices.
ii)~One LSM hook covers every syscall causing the same event and maps to a single causal event, i.e., one provenance graph edge.
Fewer interfaces must thus be instrumented and maintained across kernel versions, yielding a simpler \textit{capture model}.
Prior work, however, leaves open whether LSM hooks are stable, which we now measure.

\begin{figure}[ht!]
\centering
\includegraphics[width=\linewidth]{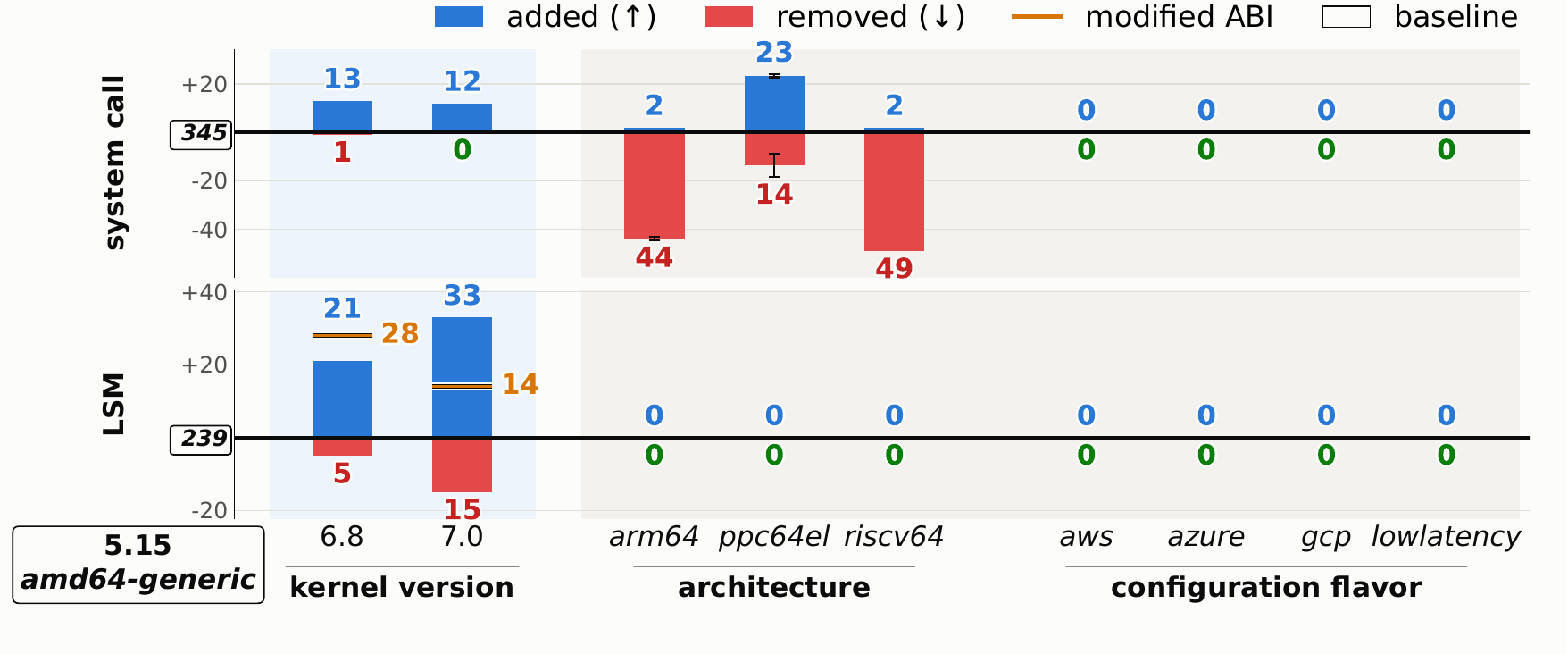}
\caption{Evolution of syscalls and LSM hooks across versions, architectures, and flavors, measured with DepSurf~\cite{zhong2025revealing}: v6.8 vs.\ v5.15, v7.0 vs.\ v6.8, and each architecture and flavor vs.\ the \textit{amd64}/\textit{generic} build of its release (avg. over versions).}
\Description{Bar chart of interfaces added (blue, up), removed (red, down), and whose ABI changed (orange line), for system calls (345 in the amd64-generic v5.15 baseline) and LSM hooks (239).
Columns compare kernel versions 6.8 and 7.0 to their predecessor, and architectures (arm64, ppc64el, riscv64) and flavors (aws, azure, gcp, lowlatency) to the amd64-generic build of the same release, averaged over versions.
System calls change little across versions but differ across architectures (44 and 49 removed on arm64 and riscv64). LSM hooks change only across versions (v6.8: 21 added, 5 removed, 28 modified; v7.0: 33, 15, and 14) and are identical across architectures and flavors.}
\label{fig:study_lsm_portability}
\end{figure}

\subsubsection{Portability}
Introduced in Linux v5.7, eBPF LSM programs run on all current Ubuntu LTS kernels (v5.15, v6.8, and v7.0). Beyond this, a capture program is portable only if its attachment interfaces persist across kernels, as any change forces adaptation.
In Fig.~\ref{fig:study_lsm_portability}, we study their evolution across kernel versions: syscalls evolve mainly through additions (a single removal), whereas LSM hooks see 20 removals and 42 modifications.
Both remain far more stable than kernel functions and tracepoints, which see thousands and over a hundred modifications per version, respectively (Appendix~\ref{sec:appendix_portability}).
Though not guaranteed stable, the LSM interface ABI changes most often through hook additions.
A \textit{capture model} can absorb changes by using only hooks common to all targeted kernels (\S~\ref{sec:modeled_edges}).

LSM hooks are also identical across the four main data center CPU architectures~\cite{fmi2025datacenterCPU} and in cloud and low-latency configuration flavors, whereas \textit{arm64} and \textit{riscv64} lack 44 and 49 syscalls (e.g., \texttt{open}, \texttt{creat}), forcing \textit{syscall-based systems} to adapt per architecture.

\begin{table*}[b]
\newcommand{\tblheadersize}{\footnotesize}
\newcommand{\tblheader}[2][1.8em]{\makebox[#1][c]{\rlap{\hspace*{-0.25em}\rotatebox[origin=lB]{35}{\tblheadersize \textit{#2}}}}}
\centering
\caption{Comparison of the entities and activities modeled by each \textit{capture system}.}
\label{tab:prov-categorisation}
\setlength{\tabcolsep}{3pt}
\begin{tabular}{ccc@{}c@{}c@{}c@{}c@{}c@{}c@{}c@{}c@{}c@{}c@{}c@{}c@{}c@{}c@{}c@{}c@{}c@{}cc}
\toprule
\multirow{2}{*}{\makecell{\textit{capture}\\\textit{system}}}&\multirow{2}{*}{model}&\multicolumn{19}{c}{entities}&activities\\
\cmidrule(lr){3-21}\cmidrule(lr){22-22}
&& \tblheader[2.5em]{\makecell{regular file}}&\tblheader{path}& \tblheader[2.5em]{\makecell{symlink}} & \tblheader{directory} & \tblheader{xattr, iattr} & \tblheader[2.5em]{\makecell{process mem.}} & \tblheader[2.5em]{\makecell{mem. page}} & \tblheader{msg} & \tblheader{shm} & \tblheader{device} & \tblheader{packet} & \tblheader[2.5em]{\makecell{packet content}} & \tblheader[2.5em]{\makecell{named pipe}} & \tblheader{socket} & \tblheader{address} & \tblheader{machine} & \tblheader{superblock} & \tblheader{argv} & \tblheader{envp} & {\footnotesize task}\\
\midrule
\camflow~\cite{pasquier_practical_2017}
& PROV-DM
& \covfull&\covfull&\covfull & \covfull & \covfull & \covfull & \covnone & \covfull & \covfull & \covfull & \covfull & \covfull & \covfull & \covfull & \covfull & \covfull & \covfull & \covfull & \covfull
& \covfull
\\
\provbpf~\cite{lim_secure_2021}
& PROV-DM
& \covfull&\covfull&\covfull & \covfull & \covfull & \covfull & \covnone & \covfull & \covfull & \covfull & \covfull & \covnone & \covfull & \covfull & \covfull & \covnone & \covnone & \covnone & \covnone
& \covfull
\\
\conprov~\cite{deng_conprov_2024}
& PROV-DM
& \covfull&\covfull&\covnone & \covnone & \covnone & \covfull & \covnone & \covnone & \covnone & \covfull & \covnone & \covnone & \covfull & \covfull & \covfull & \covnone & \covnone & \covnone & \covnone
& \covfull\\
\midrule
\nametoolTRACE~\cite{irshad_trace_2021}
& OPM
& \covfull&\covnone&\covfull & \covfull & \covnone & \covnone & \covfull & \covnone & \covnone & \covfull & \covnone & \covnone & \covfull & \covfull & \covnone & \covnone & \covnone & \covnone & \covnone
& \covfull\\
eAudit~\cite{sekar_eaudit_2024}
& \(\emptyset\)
& \multicolumn{20}{c}{not applicable since no provenance modeling was applied} \\
\bottomrule
\end{tabular}%
\end{table*}

\begin{rqanswer}{1}
System provenance is best captured at the LSM interface thanks to its TOCTOU immunity, acceptable portability, higher abstraction, and lower overhead than syscalls.
\end{rqanswer}

\subsection{\texorpdfstring{\RQ{2}}{RQ2}: What shall be captured?}
\label{sec:capturemodel_motivation}

What a \textit{system} captures depends first on the kernel objects it models as nodes.
All \textit{systems} but eAudit, which records events without indexing them into a graph, follow the PROV-DM~\cite{khalid_belhajjame_prov-dm_2013} standard or its predecessor OPM~\cite{moreau_open_2011}, where activities act upon entities over time.
Across \textit{systems}, activities are represented by tasks (process threads), whereas the kernel objects modeled as entities vary widely, even between \textit{systems} sharing the same capture location (Table~\ref{tab:prov-categorisation}).
\camflow models the broadest set, aiming to capture all information flows.
Like the other \textit{LSM-based systems}, it models paths (a file name linked to its inode) as distinct nodes; like \provbpf, extended attributes (xattr); and alone, execution arguments (\textit{argv}), environment variables (\textit{envp}), packet content, machine, and superblock.
Node attributes (e.g., the file name of a regular file) are mostly the same across \textit{systems}. Only their timestamp granularity differs: \provbpf and \conprov record seconds, eAudit nanoseconds, and \camflow, \nametoolTRACE, \nametoolCLARION, and \nametoolWINNOWER milliseconds.

\begin{figure}[t]
\includegraphics[width=\linewidth]{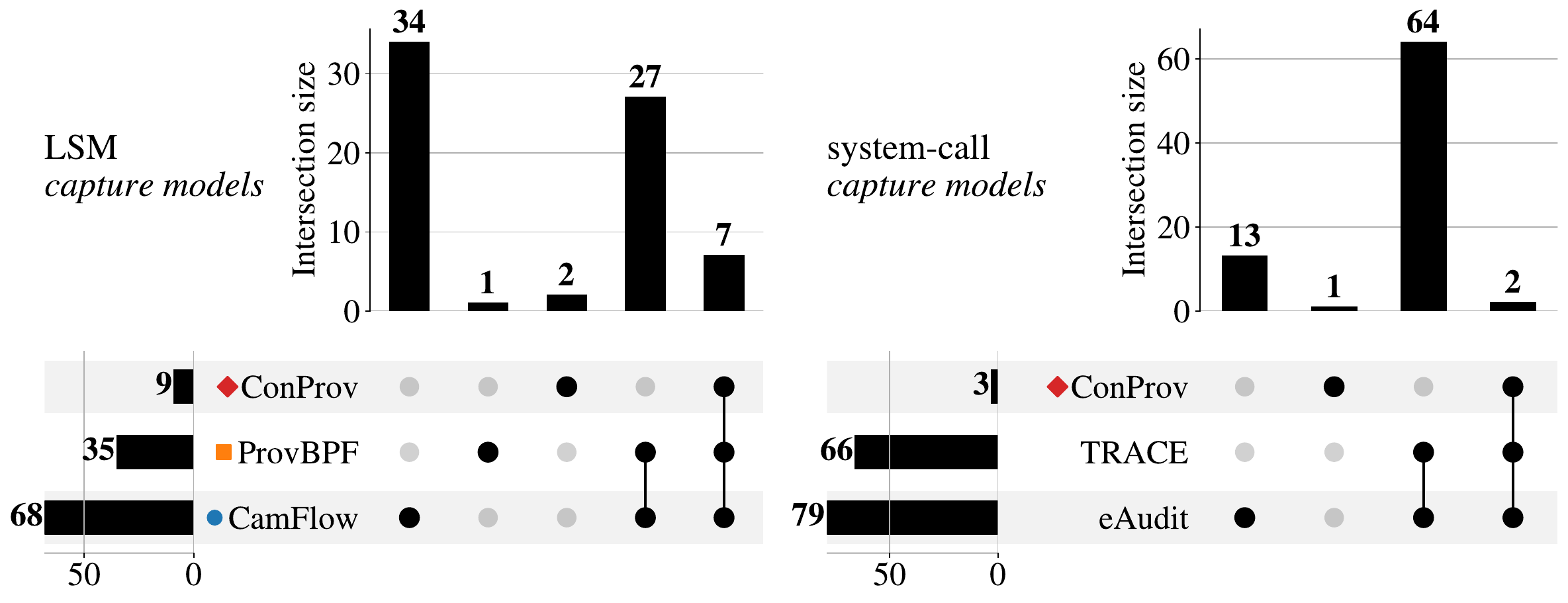}
\Description{Two UpSet plots giving each capture model's size and the size of each intersection.
LSM: CamFlow has 68 hooks, ProvBPF 35, and ConProv 9; 34 are CamFlow's alone, 1 ProvBPF's, and 2 ConProv's; 27 are shared by CamFlow and ProvBPF, and 7 by all three.
System calls: eAudit has 79, TRACE 66, and ConProv 3; 13 are eAudit's alone and 1 ConProv's; 64 are shared by eAudit and TRACE, and 2 by all three.}
\caption{Comparison of different \textit{capture models}.
We use the UpSet~\cite{upset} representation, where a row gives the size of the \textit{capture model}, and a column that of an intersection.}
\label{fig:upset}
\end{figure}

Since a kernel object is only observable at hooks referring to it, this difference implies a distinct set of interfaces each \textit{system} monitors (Fig.~\ref{fig:upset}).
Among the \textit{syscall-based systems}, eAudit monitors all 66 syscalls of \nametoolTRACE and 13 more, whereas the three \textit{LSM-based systems} agree on only 7 hooks.
\nametoolCLARION and \nametoolWINNOWER do not list their syscalls, but build on \nametoolSPADE's auditd reporter used by \nametoolTRACE and thus share its \textit{capture model}.
This reflects a fundamental issue: there is no consensus on what a \textit{system} shall capture.
Most \textit{systems} justify their \textit{capture model} only implicitly, tracing interfaces deemed important regardless of downstream needs.
A \textit{capture model} is \textit{qualified} when each monitored interface is justified by the authors. 

Beyond the modeled nodes, a \textit{capture model} is also defined by the causal events it records, whose selection first requires defining what complete provenance is.
Prior work has argued that complete provenance must capture all information flows between objects~\cite{pasquier_runtime_2018}.
However, because LSM was designed for MAC, it does not natively cover them all (e.g., memory page unmapping)~\cite{georget_verifying_2017,cimatti_information_2017}.
\camflow, for instance, relies on a patched kernel to do so.
Most of its custom hooks have since been added to mainline.
Moreover, the problem with such breadth is not the precision it adds but the noise of signals not always useful for downstream use cases, and the data volume, which raises storage and computational cost.
This matters, as state-of-the-art PIDSs rely on much simpler graphs: only task, regular file, and socket nodes~\cite{bilot2025sometimes}.
Although LSM hooks reportedly cover all relevant interactions between kernel objects~\cite{edwards_runtime_2002,jaeger_consistency_2004}, the precise subset of interest remains ambiguous.
This raises a central question for security-oriented provenance: must a \textit{system} capture all information flows, or only a subset of causal events of interest?



\begin{rqtentative}{2}
\textit{Capture models} diverge: \camflow tracks all information flows (requiring a patched kernel and adding noise), while others select LSM hooks or syscalls without \textit{qualifying} them.
\end{rqtentative}

\subsection{\texorpdfstring{\RQ{3}}{RQ3}: How shall captured objects map to graph nodes soundly and concisely?}
\label{sec:graphmodel_motivation}

Beyond where and what to capture, how captured kernel objects map to graph nodes determines the graph's size and soundness.
A graph is sound when:
(S1)~every node is complete, i.e., no attribute is left empty (e.g., a task node lacking its PID or executable name), which depends on state representation;
(S2)~each kernel object is represented by one node or one chain of versioned nodes: neither conflated with another (e.g., two processes successively assigned the same recycled PID shown as one task) nor split (e.g., one inode shown as two nodes), which depends on unique identification; and
(S3)~every edge relates two existing nodes, which requires emitting every referenced node, losing none.

\subsubsection{State Representation}
\label{sec:motivation_state}

Emitting a new node per state yields an acyclic graph.
Cycles are sometimes deemed problematic as they blur causal relationships between entities and activities~\cite{pasquier_runtime_2018}, yet neither PROV-DM nor OPM imposes acyclicity.
\camflow, \conprov, and \nametoolWINNOWER create a new state for every interaction, even if the object is unmodified, an approach we term Exhaustive State Versioning (ESV).
Linking each new state to its predecessor keeps the graph acyclic, but every interaction adds nodes and edges, inflating storage and runtime overhead. In contrast, collapsing all states onto a single node introduces cycles, an approach we term Persistent Object Identity (POI), adopted by \nametoolTRACE and \nametoolCLARION.
This yields smaller graphs, but discards when an object was modified, making some analyses less precise or impossible.
\provbpf takes a middle ground we term Selective State Versioning (SSV): it emits a new node only when an interaction modifies an attribute (e.g., a rename), and reuses it otherwise (example in Appendix~\ref{sec:appendix_versioning_approaches}). 

To quantify their effect on graph size, we run 12 benign scenarios representative of production activity (e.g., an opensmtpd mail server sending and receiving mail; exhaustive list in Appendix~\ref{sec:appendix_benign_workloads}) for 10 minutes, 10 times.
We capture provenance with \camflow, which natively implements ESV, then transform the graphs to emulate the other two approaches: i)~removing version edges and merging same-object state nodes (POI); ii)~versioning only state-modifying events (SSV).
We merge redundant edges sharing source, destination, and type.
We find that ESV produces the largest graphs (details in Appendix~\ref{sec:appendix_versioning_approaches}), growing on average by 139k records/min. (nodes+edges), an order of magnitude more than SSV (16k/min.) and POI (15k/min.).
SSV adds only 1.1k records/min. to POI: ESV thus spends nearly all its records on versioning unmodified states and on the redundant edges this versioning prevents merging. 

Moreover, the cycles introduced by reusing nodes (POI or SSV) do not necessarily prevent causal tracing, weakening ESV's main justification.
Structural properties preserve interpretability: each network connection maps to a distinct socket, and process lifecycle events create fresh nodes (i.e., \texttt{fork}/\texttt{clone}/\texttt{execve} create new task nodes).
Cycles arise mainly from long-lived, repeatedly accessed objects such as files.
Edges incident to the same node can be ordered by their timestamps, if their resolution is fine enough.

SSV and POI, however, have a limitation at the LSM capture location: allocation hooks trigger before the object is fully initialized (e.g., at \texttt{task\_alloc}, the task's PID is not yet allocated).
ESV mitigates this by linking an incomplete node to its later, more complete versions; POI does not, keeping only the node captured at allocation. SSV mitigates it only if the object is later modified, which is rare given the small POI--SSV size difference. Some nodes thus remain incomplete, violating (S1).
SSV and POI hence require deferring node emission until initialization, or post-processing the graph.

\subsubsection{Unique Identification}
\label{sec:motivation_unique_id}
\camflow and \provbpf annotate each traced object with a UUID drawn from an atomic counter, satisfying (S2).
Both, however, require a custom kernel: \camflow stores it in the security blobs of its custom LSM, \provbpf in patched eBPF object-local storage for additional object types, still partly absent from mainline today.
All the other \textit{systems} instead identify entities with volatile attributes.
Tasks, for instance, are sometimes identified by their PID, which the kernel recycles once a process exits and which is not unique across PID namespaces. Files are sometimes identified by their inode number or file name: inode numbers are unique only within filesystems and are reused after deletion, while a file name may denote different files over time (e.g., after a rename).
Such volatile identifiers violate (S2): distinct objects may share one node, undermining downstream use cases.

\begin{rqtentative}{3}
ESV's acyclicity inflates the graph, while POI discards when an object was modified; versioning only modified states (SSV) is a promising compromise, but requires emitting complete nodes (S1) and stable object identifiers (S2).
\end{rqtentative}

\section{\nametool: Capturing Qualified LSM Events}
\label{sec:recap}

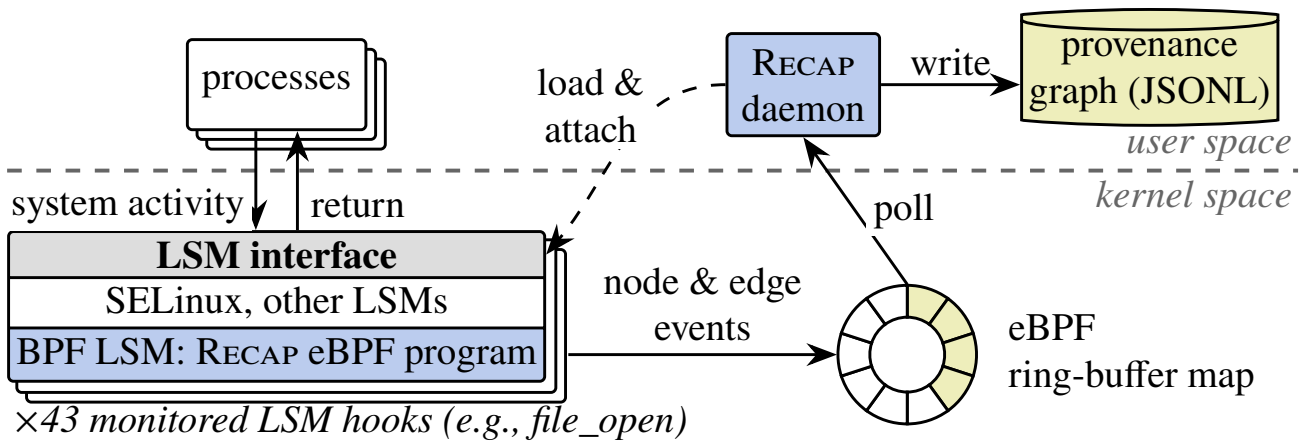
\begin{figure}[ht!]
\centering
\resizebox{\columnwidth}{!}{%
\begin{tikzpicture}[
font=\footnotesize,
box/.style={draw, semithick, rounded corners=1pt, align=center,
inner sep=3pt, minimum height=6.5mm, fill=white},
stack/.style={box, double copy shadow={shadow xshift=0.7mm,
shadow yshift=-0.7mm, draw, fill=white}},
capt/.style={fill=captBlue},
store/.style={fill=storeYellow},
arr/.style={-{Stealth[length=2.2mm]}, semithick},
ctrl/.style={arr, dashed},
elabel/.style={font=\footnotesize, align=center, fill=white, inner sep=1.5pt},
]
\node[stack] (proc) at (1.0, 2.22) {processes};
\node[box, capt] (daemon) at (4.8, 2.22) {\nametool\\daemon};
\node[box, store, cylinder, shape border rotate=90, aspect=0.08, inner sep=1.5pt]
(log) at (7.30, 2.29) {provenance\\graph (JSONL)};
\node[box, fill=none, inner sep=1.6pt, rectangle split, rectangle split parts=3,
rectangle split part fill={hdrGrey, white, captBlue}] (progs) at (1.0, 0.62)
{\textbf{LSM interface}
\nodepart{two}SELinux, other LSMs
\nodepart{three}BPF LSM: \nametool eBPF program};
\begin{scope}[on background layer]
\draw[semithick, fill=white, rounded corners=1pt]
([shift={(1.4mm,-1.4mm)}]progs.south west) rectangle ([shift={(1.4mm,-1.4mm)}]progs.north east);
\draw[semithick, fill=white, rounded corners=1pt]
([shift={(0.7mm,-0.7mm)}]progs.south west) rectangle ([shift={(0.7mm,-0.7mm)}]progs.north east);
\end{scope}
\node[font=\footnotesize\itshape, anchor=north west, inner sep=1pt] at ([yshift=-1.25mm]progs.south west)
{$\times$43 monitored LSM hooks (e.g., file\_open)};
\coordinate (rbc) at (progs.three east -| 5.55, 0);
\node[circle, minimum size=10mm, inner sep=0pt] (rb) at (rbc) {};
\begin{scope}[shift={(rbc)}]
\foreach \i in {0,...,9} {
\ifnum\i<4 \def\slotfill{storeYellow}\else\def\slotfill{white}\fi
\draw[semithick, fill=\slotfill]
(90-\i*36:5mm) arc[start angle=90-\i*36, end angle=54-\i*36, radius=5mm]
-- (54-\i*36:2.7mm) arc[start angle=54-\i*36, end angle=90-\i*36, radius=2.7mm]
-- cycle;
}
\end{scope}
\node[anchor=west, align=left] at ([xshift=1mm]rb.east) {eBPF\\ring-buffer map};
\draw[dashed, thick, black!60] (progs.west |- 0, 1.60) -- (8.37, 1.60);
\node[font=\footnotesize\itshape, black!60, anchor=south east, inner sep=1pt] at (8.37, 1.63) {user space};
\node[font=\footnotesize\itshape, black!60, anchor=north east, inner sep=1pt] at (8.37, 1.57) {kernel space};
\draw[arr] ([xshift=-1.5mm]proc.south) -- ([xshift=-1.5mm]progs.north)
node[elabel, pos=0.76, left=0.5pt] {system activity};
\draw[arr] ([xshift=1.5mm]progs.north) -- ([xshift=1.5mm]proc.south)
node[elabel, pos=0.24, right=1pt] {return};
\draw[ctrl] (daemon.west) .. controls (3.55, 2.22) and (3.45, 1.6) .. (progs.text east)
node[elabel, pos=0.3, left=1pt] {load \&\\attach};
\draw[arr] ([xshift=1.6mm]progs.three east) -- (rb.west)
node[elabel, fill=none, midway, above=1pt] {node \& edge\\events};
\draw[arr] (rb.north) -- (daemon.south) node[elabel, midway, right=2pt] {poll};
\draw[arr] (daemon.east) -- (daemon.east -| log.west) node[elabel, fill=none, midway, above] {write};
\end{tikzpicture}}
\caption{Architecture of \protect\recap: 43 eBPF programs (one per hook), attached via BPF LSM after all other LSMs. Nodes and edges are sent to a user-space daemon via a ring buffer.}
\Description{Block diagram: monitored processes trigger 43 LSM hooks (e.g., file_open). At each hook, SELinux and other LSMs run first, then the BPF LSM runs RECAP's eBPF program, loaded and attached by the RECAP daemon. The program sends node and edge events to an eBPF ring buffer, which the daemon polls and writes to disk as a JSONL provenance graph.}
\label{fig:capture_architecture}
\end{figure}

Guided by the insights of \S~\ref{sec:motivation}, we now propose and implement a novel \textit{capture system}: \recap. It captures provenance at the LSM interface, using one eBPF program per hook of its \textit{qualified capture model} (Fig.~\ref{fig:capture_architecture}).
A user-space daemon loads and attaches each program, then receives the captured events and writes them to disk.
Events pass through a 4\,MiB ring buffer shared by all CPUs, the most efficient eBPF map for this purpose~\cite{liu_understanding_2024}; it keeps \recap frugal while losing no record under nominal load and few under saturation (\S~\ref{sec:eval_data_loss}). Its size is adjustable.

Each hook captures a causal event involving two or more kernel objects. We represent the objects as nodes and their causal relationships as edges in the provenance graph.
We now present our threat model (\S~\ref{sec:threat_model}), the objects \recap models as nodes (\S~\ref{sec:modeled_nodes}), the \textit{capture model} of hooks represented as edges (\S~\ref{sec:modeled_edges}), and the capture mechanism (\S~\ref{sec:capture_mechanism}).

\subsection{Threat Model}
\label{sec:threat_model}
We consider attacks launched from user space against a monitored host or its deployed services, either remotely or locally.
These attackers, initially unprivileged, control the user-space memory of their processes, and may thus attempt TOCTOU races against the capture (\S~\ref{sec:rq1}).
They may also achieve privilege escalation.

We adopt the standard threat model of \textit{systems} studied in \S~\ref{sec:motivation}.
The Trusted Computing Base (TCB) comprises the kernel, every eBPF program it runs, and the capture's user-space daemon and stored graphs.
Since only privileged users can alter these components, the TCB also includes these users.
We assume the TCB is uncompromised when the capture starts; attacks subverting it, such as rootkits, malicious eBPF programs, or physical attacks, could defeat any \textit{system} and are out of scope.
An attacker who escalates privileges thereby compromises the TCB: the escalation itself is captured, but only records already exported off-host remain trustworthy, as any record on the host may then be tampered with.
Finally, as for any \textit{system} relying on a bounded buffer, flooding it so that the records of malicious activity are lost~\cite{sekar_eaudit_2024} is out of scope.
We discuss mitigations for these two limitations in \S~\ref{sec:eval_sec_discussion}.
\recap's design follows from this model: LSM hooks resist TOCTOU races, and its eBPF programs run in the kernel, within the TCB, where only privileged users can load, detach, or even list them.

\subsection{Captured Kernel Object Types (Nodes)}
\label{sec:modeled_nodes}

\textit{Capture systems} differ in the kernel objects they model (\S~\ref{sec:capturemodel_motivation}).
\camflow models the largest set of entities, some of which complicate the graph's topology.
\recap instead adopts a more compact set.
We model as nodes only kernel objects with their own lifetime and identity whose interactions carry security-relevant causality.
As entities, we model all inode types (regular file, directory, character and block device, named pipe, socket, and symlink), superblocks (filesystems), \texttt{ipc\_permission} objects (System~V IPC), and addresses (network endpoints).
As in prior work, activities are task nodes.

\recap omits several node types of prior work, folding their information into node or edge attributes.
Where \camflow and \provbpf model inode attributes (iattr, xattr) as distinct nodes, \recap keeps only important ones (e.g., the file mode) as attributes of inode nodes.
Covering every access and modification is costly and adds no value.
Likewise, where some \textit{systems} model file paths and open files as nodes, \recap records the path as an attribute of inode nodes, and execution arguments and environment variables as edge attributes instead of \textit{argv} and \textit{envp} nodes.
\recap also has no process memory node (state shared by a process's threads: credentials and thread-group): it records the credentials as attributes of task nodes (real and effective UID/GID, and capabilities).

The remaining omissions avoid fragmenting one interaction into many short-lived objects.
Instead of packet and packet content nodes, \recap captures a socket's connection to a network address.
Similarly, rather than a msg node per IPC message, it models only the IPC object (\texttt{ipc\_permission}), which outlives its messages.

This simplifies the graph but keeps security-relevant causality.

\subsection{\textit{Qualified Capture Model} (Edges)}
\label{sec:modeled_edges}

Other \textit{systems}' hooks raise two issues: i)~some redundantly cover the same causal event (e.g., \camflow covers file creation with both \texttt{inode\_alloc} and \texttt{inode\_create}); ii)~some events are partially covered (e.g., \provbpf captures only received network packets, as it hooks the packet layer instead of the message layer).

Instead of capturing all information flows, \recap adopts a selective yet \textit{qualified capture model}, keeping only the hooks needed for our security use cases and justifying every exclusion.
As LSM covers all MAC operations, object allocation, deallocation, and interactions~\cite{edwards_runtime_2002,jaeger_consistency_2004}, we start from the 273 LSM hooks of kernel v7.0.
Since the LSM interface evolves (\S~\ref{sec:rq1}), we exclude the 48 hooks not in every Ubuntu LTS kernel (v5.15, v6.8, v7.0).

We then remove the 46 hooks functionally outside security use cases (Appendix~\ref{sec:appendix_lsm_categorization_out_of_scope_func}):
LSM helpers serving only MAC modules (converting security IDs and contexts, initializing labels), observability hooks (e.g., perf), and hooks the eBPF verifier blacklists~\cite{ebpfblacklistcommit}.

We next discard the 102 hooks covering irrelevant events and objects (exhaustive list in Appendix~\ref{sec:appendix_lsm_categorization_out_of_scope_obj_events}).
A hook is irrelevant if it covers: (a) a kernel object we do not model (\S~\ref{sec:modeled_nodes}); (b) an event carrying no security-relevant causality between distinct objects; or (c) an event whose security relevance is real but marginal, while its high frequency would drown the graph in noise.
By (a), we discard the hooks covering the message ring (the kernel log buffer), keys (caching cryptographic tokens), memory addresses (e.g., mappings), loaded data, filesystem contexts, mount-option structures, System~V semaphores, and the credential structure.
Since we model the socket as a single entity, we exclude its network-layer representation (\texttt{sock}). We drop the Android-specific Binder IPC hooks.
We do not model hard-link creation either: the linked inode is observed whenever a task accesses it.
By (b), we drop the credential-reading hooks, which carry no causality. We also drop process-group changes, reported in only two uninformative cases: a self-promotion to group leader and a change right after a fork, which the task allocation hook already covers.
Likewise, we drop the hooks reading and writing socket options, which govern protocol- and link-layer behavior.
By (c), we capture neither object deallocation, scheduling and resource-limit changes, nor the reads and writes of inode attributes and extended attributes. The latter mostly record an inode's timestamps, size, or metadata such as MIME types or access-control labels. All report minor but very frequent changes, a major source of noise.
Lastly, instead of modeling open files as nodes, we abstract inode access through file openings, each a relation from a task to an inode.
This is cheaper than the generic access hooks (\texttt{file\_permission} and \texttt{inode\_permission}), which fire on nearly every read and write and require parsing their arguments to recover the causal event. It also remains complete, as an inode's content is only accessible via an open file.
A dedicated hook covers file descriptors shared across processes (e.g., over a Unix socket).

We then remove 34 redundant LSM hooks.
Several retained hooks capture a causal event another one already records; from each such group, we keep the hook giving access to every argument we need.
The first form of redundancy arises when several hooks intercept the same operation along its execution path, either at different times (e.g., before and after a socket is created) or at different VFS layers (the inode- and path-level variants of a filesystem operation).
The inode/path pairs are the most frequent (six cases).
We prefer the path-level hook: it fires earlier, while the full \texttt{struct path} is still in scope, and resolves semantically meaningful paths.
The inode-level hook sees only the raw \texttt{struct inode} and may fire again on overlayfs copy-up, creating hard-to-attribute duplicate events.
The second arises when a generic hook lies in the same execution flow as more specific hooks (e.g., a single hook covers the allocation of any inode, whatever its type, subsuming the per-type creation hooks). We keep the generic hook.
This leaves 43 hooks.



These 43 \textit{qualified} hooks (Appendix~\ref{sec:appendix_lsm_categorization_capture_model}) cover five event categories.
i)~I/O: filesystem operations on every inode type:
creation, regular-file deletion, renaming, permission and ownership changes, and access, plus superblock lifecycle and mount activity (mounting, unmounting, \texttt{chroot}/\texttt{pivot\_root}, quota operations).
ii)~task: creation and execution, credential changes (UID/GID and capabilities), process control (\texttt{prctl}), and inter-task operations (\texttt{ptrace}, signal delivery).
iii)~IPC: System~V message queues and shared memory.
iv)~network: socket creation, binding, connection, listening, accepting, sending, receiving, and shutdown.
v)~kernel extension: eBPF and kernel-module loading.
The main blind spot is user-space memory activity.
Other operations are unobserved by design: they concern unmodeled objects (\S~\ref{sec:modeled_nodes}) or omitted events.

Among the non-portable hooks we removed, one matters for security: \texttt{userns\_create}. It covers user namespace creation, a vector for privilege escalation and container escapes in cloud-native environments~\cite{jarkas_container_2025}.
Introduced in Linux v6.1, it is missing only from older LTS series, all reaching end of life by December 2026.
For now, we cover user namespace creation only when it occurs through \texttt{clone} with the \texttt{CLONE\_NEWUSER} flag, a limitation discussed in \S~\ref{sec:eval_sec_discussion}.

\subsection{Capture Mechanism}
\label{sec:capture_mechanism}

Each hook's eBPF program emits graph nodes and edges.
Both are timestamped with nanosecond granularity, preserving the ordering required for causal tracing.
Table~\ref{tab:graphnodemodelling} lists the kernel object types represented as nodes and their captured attributes.
Some edges carry additional attributes: execution events record program arguments and environment variables, and permission changes the new mode.

\begin{table}[h!]
\caption{\protect\recap's data schema: tasks and inodes are keyed by a UUID in eBPF local storage, others by their \textbf{bold} attributes.}
\label{tab:graphnodemodelling}
\centering
\setlength{\tabcolsep}{2.5pt}
\begin{tabular}{@{}>{\raggedright}p{0.36\linewidth}>{\raggedright\arraybackslash}p{0.56\linewidth}c@{}}
\toprule
entities and activities&\multicolumn{2}{c}{attributes}\\
\midrule
task&real and effective UID/GID, executable name, cgroup ID, PID, PID namespace, effective capability set&\multirow{10}{*}{\rotatebox{90}{\textbf{boot\_id}, hostname, timestamp}}\\
\cmidrule(lr){1-2}
regular file, directory, device, named pipe, socket, symlink (inodes)& inode number, absolute path, mode; type and state for sockets; target for symlinks\\
\cmidrule(lr){1-2}
superblock&\textbf{s\_uuid}, \textbf{device number}\\
\cmidrule(lr){1-2}
ipc\_permission&\textbf{id}, \textbf{ipc\_ns}, ipc\_class (msg or shm)\\
\cmidrule(lr){1-2}
address&\textbf{IP}, \textbf{port}, \textbf{net\_ns}, address family\\
\bottomrule
\end{tabular}
\end{table}

\subsubsection{State Representation}
\recap adopts SSV: an object is versioned only when one of the attributes modeled in the provenance graph changes (\S~\ref{sec:motivation_state}).
Versioning edges link successive states.
Unlike \provbpf, which uses an in-kernel filter on each event to decide whether to version the object, \recap takes this decision by construction: the monitored hooks are partitioned at design time into state-modifying hooks (e.g., \texttt{path\_rename}), which emit a new object version, and use-only hooks, which only emit an edge to the existing node.
No attribute is stored or compared and no condition is evaluated at runtime: the firing hook alone decides whether to version the object.
To avoid re-emitting full nodes, \recap identifies each object by a UUID, which edges refer to.

\subsubsection{Unique Identification and Deferred Emission}
\label{sec:unique_id}

Each modeled kernel object needs an identifier stable over its lifetime.
For some object types, kernel attributes suffice (Table~\ref{tab:graphnodemodelling}): \texttt{s\_uuid} and device number for superblocks, as pseudo-filesystems (e.g., \texttt{tmpfs}) share a null \texttt{s\_uuid}; \texttt{id} and IPC namespace for \texttt{ipc\_permission} objects; and IP address, port, and network namespace for addresses. Stable and unique per boot, they form a primary key with the boot ID.

Tasks and inodes, however, cannot be reliably identified using their attributes alone.
PIDs are reused over time and are not globally unique across PID namespaces.
Likewise, inode numbers are scoped to a filesystem and may be reused after deletion.
Moreover, other attributes change over an object's lifetime (e.g., renaming a file changes its path, not its inode number).
Using such attributes would therefore risk combining distinct objects or splitting the same object across multiple nodes.
To address this, \recap uses eBPF object-local storage to attach a generated UUID directly to each task and inode.
A global atomic counter assigns a new UUID when the object is allocated, or upon first observation if allocation was not captured.
The UUID remains attached to the kernel object for the duration of its lifetime.
As the counter never hands out the same value twice, no identifier is shared by two objects (S2), a portable guarantee that requires no kernel patch.
This also reduces capture overhead: once a node is emitted, later events only reference its UUID instead of retransmitting its attributes.
For example, if a task opens a file repeatedly, all its edges refer to the UUID stored on the inode.

A complication arises from where LSM hooks sit. To implement MAC, an LSM labels an object during its creation; the hooks covering object allocation therefore fire before the object is fully initialized.
For instance, an inode lacks its inode number when its allocation hook fires, and a task its PID.
Emitting nodes there would leave them incomplete, so we propose a two-phase scheme:
\begin{enumerate}
\item \textbf{Allocation phase.} When a new object is observed at allocation time, \recap assigns it a UUID and marks it incomplete, without emitting it to the ring buffer.
\item \textbf{Finalization phase.} On the first interaction with the object, \recap checks whether it is initialized:
\begin{itemize}
\item if the object has no UUID, it was not seen at allocation; \recap assigns one and emits the node immediately;
\item if it already has a UUID but is flagged incomplete, \recap emits the node, now with all its attributes, and clears the flag.
\end{itemize}
\end{enumerate}

Deferring emission cannot miss a state change, since every security-relevant modification is instrumented and, as an interaction, triggers the finalization phase.
This ensures that every used object is emitted with complete attributes (S1).
Since its node is emitted before the first edge, only data loss could cause dangling edges (S3).
It also avoids partially initialized nodes for never-used objects (e.g., a file created but never accessed).
It is a prerequisite for SSV at the LSM interface, not an optimization (\S~\ref{sec:graphmodel_motivation}).

\subsection{Comparison with Existing \textit{Capture Systems}}
\label{sec:recap_comparison}

Table~\ref{tab:RECAP_comparison} compares \recap with prior \textit{systems} along the capture means (eBPF being the most suitable) and the three RQs of \S~\ref{sec:motivation}.

Like \conprov, \camflow, and \provbpf, \recap captures provenance at the LSM interface (\RQ{1}).
\camflow and \recap have the only \textit{qualified capture models}, but \recap curates 43 hooks, not all information flows (68 hooks), with nanosecond timestamps like eAudit, finer than the others' (\RQ{2}).
For object representation (\RQ{3}), \recap adopts SSV like \provbpf, but only \recap versions by construction and ensures complete nodes.
It is also the only one identifying objects uniquely on an unpatched kernel: \camflow and \provbpf attach UUIDs but need a custom kernel, while others rely on volatile attributes, violating (S2).

\begin{table}[t]
\centering
\caption{\protect\recap vs.\ related work on \RQ{1} (capture location), \RQ{2} (\textit{capture model}), and \RQ{3} (representation).}
\label{tab:RECAP_comparison}
\footnotesize
\setlength{\tabcolsep}{1pt}
\renewcommand{\covfull}{\scalebox{0.7}{\usebox{\covfullbox}}}
\renewcommand{\covnone}{\scalebox{0.7}{\usebox{\covnonebox}}}
\sbox0{
\begin{tabular}{@{}cc@{\hspace{4pt}}ccc@{\hspace{4pt}}ccc@{}}
\toprule
\multirow{2}{*}{\makecell{\textit{capture}\\\textit{system}}}&\multirow{2}{*}{\makecell{eBPF}}&\multirow{2}{*}{\makecell{\RQ{1}}}&\multicolumn{3}{c}{\RQ{2}}&\multicolumn{2}{c}{\RQ{3}}\\
\cmidrule(lr){4-6}
\cmidrule(lr){7-8}
&&&\#&\textit{qualified}&timestamp&state representation&unique id.\\
\midrule
\nametoolTRACE
&\covnone &\multirow{4}{*}{\rotatebox[origin=c]{90}{syscalls}} & 66
& \covnone&ms&POI & \multirow{5.5}{*}{\makecell{$\sim$ (volatile\\attributes)}}\\
\nametoolCLARION&\covnone
&  & --
& \covnone&ms&POI
\\
\nametoolWINNOWER&\covnone
&  & --
& \covnone&ms&ESV
\\
eAudit&\covfull&&79&\covnone&ns&\(\emptyset\)\\
\cmidrule(lr){1-7}
\conprov&\covfull&\multirow{5.5}{*}{\rotatebox[origin=c]{90}{LSM}}  & 9&\covnone&s&ESV& \\
\cmidrule(lr){4-8}
\camflow&\covnone& & 68&\covfull&ms&ESV&\multirow{2}{*}{\makecell{\covfull{} (patched\\kernel)}}\\
\provbpf
&\covfull&&35&\covnone&s&SSV (runtime filter)\\
\cmidrule(lr){4-8}
\recap&\covfull&&43&\covfull&ns&SSV (by construction)&\makecell{\covfull{} (unpatched\\kernel)}\\
\bottomrule
\end{tabular}}%
\ifdim\wd0>\linewidth\resizebox{\linewidth}{!}{\usebox0}\else\usebox0\fi
\end{table}

\section{Evaluating the Capture}
\label{sec:evaluation}

We evaluate \recap along the axes on which our preliminary study in \S~\ref{sec:motivation} showed existing \textit{capture systems} fall short.
First, we compare \recap against all existing \textit{systems} on \textit{capture model} coverage (\S~\ref{sec:eval_coverage}) and portability (\S~\ref{sec:eval_portability}). \nametoolTRACE represents \nametoolCLARION and \nametoolWINNOWER as they share the same implementation based on \nametoolSPADE.
Then, we compare \recap's overhead (\S~\ref{sec:eval_performance}) and robustness to data loss (\S~\ref{sec:eval_data_loss}) against the \textit{LSM-based systems} only (\camflow, \provbpf, and \conprov).
Despite their potential efficiency and robustness to data loss~\cite{sekar_eaudit_2024}, we exclude \textit{syscall-based systems} from these experiments. Provenance is best captured at the LSM interface (\S~\ref{sec:rq1}), and prior work~\cite{houssel2026study} shows they differ too much in implementation for a meaningful empirical comparison (e.g., eAudit emits raw binary logs, not a provenance graph).
More fundamentally, eAudit and \nametoolTRACE record syscall logs: the graph is later built by parsing the syscall arguments, which identify objects only by volatile attributes distinct objects may share (e.g., two files with the same path in two containers, or two processes with the same PID in two PID namespaces), so the reconstructed graph merges them, violating (S2).
The \textit{LSM-based systems}, by contrast, all deploy as systemd services and share \recap's data model (PROV-DM) and file format (JSONL).
We slightly modify \conprov to make it capture the whole system instead of scoping the capture to a single container as originally intended, and fix a buffer overflow preventing long runs (a bug we reported).
Each \textit{system} runs on its own Fedora Server 35 VM (the only OS running the patched kernels of \camflow and \provbpf), with 12 vCPUs and 8\,GiB RAM.

\subsection{Coverage}
\label{sec:eval_coverage}

Except for \camflow, whose \textit{capture model} covers all information flows by construction~\cite{pasquier_runtime_2018}, the completeness of \textit{capture systems} has only been tested dynamically, e.g., with ProvMark~\cite{chan2019provmark}, which compares the graph recorded for a test activity against a known ground truth and thus only covers the activities it exercises.
In contrast, we justify the inclusion and exclusion of every LSM hook in our \textit{capture model} (\S~\ref{sec:modeled_edges}), and compare it with the others in Table~\ref{tab:coverage_matrix}.
Information flow, entirely covered by \camflow, does not encompass all causal events of interest: many security-relevant events are not flows between kernel objects but changes to the state of a task or of the system (e.g., capability change, \texttt{prctl}, \texttt{chroot}, mounting).
\camflow predates the LSM hooks covering eBPF, so it misses eBPF program loading.
It also covers signals only partially, as kill signal handling is still left as a \texttt{TODO} in its source code.
Signals raised by the kernel itself (e.g., \texttt{SIGSEGV} on an invalid memory access) are not seen by any \textit{system}, as neither LSM hooks nor syscalls cover them.
The last rows list events \recap omits (\S~\ref{sec:modeled_edges}): memory mapping and file locks concern unmodeled objects (\S~\ref{sec:modeled_nodes}), \texttt{ioctl} is redundant with file openings, and attribute accesses and deallocations are frequent, adding noise for little security value.

\begin{table}[t]
\centering
\newcommand{\thirdquartermoon}{\moon{75}}
\newcommand{\tblheader}[1]{{\normalsize#1}}
\caption{Event coverage of \protect\recap and related \textit{capture systems}: fully (\covfull{}), partially (\covpart{}), and not (\covnone{}) captured.}
\label{tab:coverage_matrix}
\setlength{\tabcolsep}{2pt}
\setlength{\fboxsep}{3pt}
\renewcommand{\arraystretch}{0.85}
\resizebox{\linewidth}{!}{
\begin{tabular}{l c c c c cc}
\toprule
causal events & \tblheader{\recap} & \tblheader{\camflow} & \tblheader{\provbpf} & \tblheader{\conprov} & \tblheader{eAudit} & \tblheader{\nametoolTRACE} \\
\midrule
inode access, lifecycle & \covfull & \covfull & \covpart & \covpart & \covfull & \covpart \\
inode metadata change & \covpart & \covfull & \covfull & \covnone & \covpart & \covpart \\
symlink read, FD sharing & \covfull & \covfull & \covpart & \covnone & \covnone & \covnone \\
superblock, mount op. & \covfull & \covpart & \covnone & \covnone & \covnone & \covnone \\
task creation, execution & \covfull & \covfull & \covfull & \covpart & \covfull & \covfull \\
signal delivery & \thirdquartermoon & \covpart & \covnone & \covnone & \covpart & \covpart \\
\texttt{ptrace} & \covfull & \covfull & \covnone & \covnone & \covfull & \covfull \\
task identity change & \covfull & \covfull & \covfull & \covnone & \covfull & \covfull \\
capability change & \covfull & \covpart & \covnone & \covfull & \covnone & \covnone \\
\texttt{prctl} & \covfull & \covnone & \covnone & \covnone & \covnone & \covnone \\
module, eBPF loading & \covfull & \covpart & \covnone & \covnone & \covpart & \covpart \\
user namespace creation & \covpart &\covpart &\covpart & \covpart & \covpart & \covpart \\
IPC & \covfull & \covfull & \covfull & \covpart & \covnone & \covnone \\
socket setup & \covfull & \covfull & \covfull & \covpart & \covpart & \covpart \\
socket send, receive & \covfull & \covfull & \covpart & \covpart & \covfull & \covfull \\
socket shutdown & \covfull & \covnone & \covnone & \covnone & \covnone & \covnone \\
\midrule
extended inode attributes & \covnone & \covfull & \covfull & \covnone & \covnone & \covnone \\
open file lock, \texttt{ioctl} & \covnone & \covfull & \covfull & \covpart & \covpart & \covpart \\
memory mapping & \covnone & \covfull & \covfull & \covnone & \covfull & \covfull \\
object deallocation & \covnone & \covfull & \covfull & \covpart & \covnone & \covnone \\
\bottomrule
\end{tabular}
}
\end{table}

To assess which malicious activity \recap sees, we quantify its coverage against the MITRE ATT\&CK Enterprise matrix~\cite{mitre_attack_enterprise_matrix}, which models the enterprise threat surface as the objectives an attacker may pursue (tactics), the techniques achieving them, and the data components needed to identify a technique (e.g., File Deletion for command history clearing).
Restricting the matrix to the Linux and Containers platforms and excluding Windows-specific components, \recap covers 73 of the 96 remaining components.
Labeling a technique fully visible when at least one of its analytics relies solely on covered components and partially visible when only some are observed, we find \recap fully sees 259 of the 368 techniques and sub-techniques, partially sees 106, and misses only 3 (per-tactic distribution in Appendix~\ref{sec:appendix_mitre}).
These gaps stem mostly from Network Traffic Content (66 cases), Application Log Content (34), and OS API Execution (15).
The latter is only partially covered as our \textit{capture model} misses some syscalls (e.g., memory mapping and time retrieval); the rest concern metadata or web-application data such as Web Credential usage.
\recap thus offers a comprehensive basis for host monitoring, to be complemented by application-level tools.


\begin{figure*}[b]
\centering
\includegraphics[width=\linewidth]{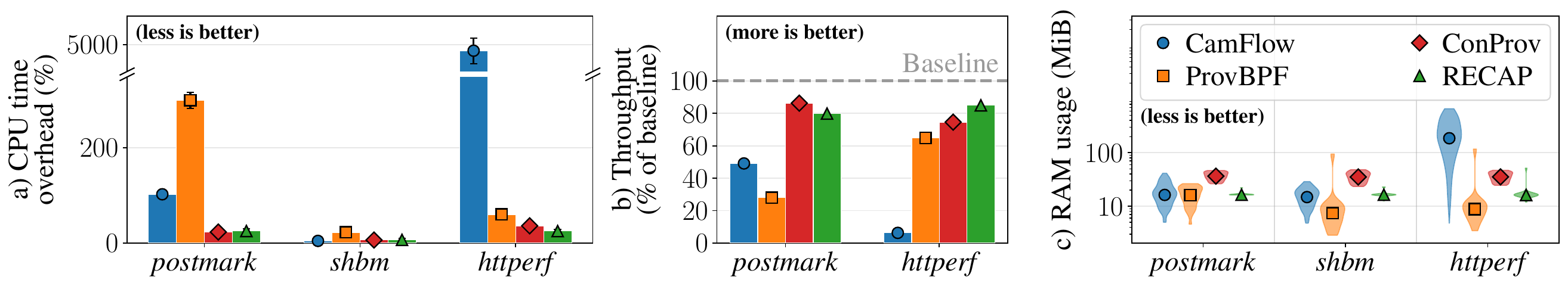}
\caption{Overhead of the \textit{LSM-based systems} when capturing provenance graphs.}
\label{fig:evaluation_runtimecost}
\Description{Three panels for CamFlow, ProvBPF, ConProv, and RECAP on \textit{postmark}, \textit{shbm}, and \textit{httperf}: a) CPU-time overhead, b) throughput as a share of the baseline (disk for \textit{postmark}, network for \textit{httperf}), and c) RAM usage on a log scale.
RECAP is among the lowest: about 25\% overhead on \textit{postmark} and \textit{httperf} and 7\% on \textit{shbm}, 80\% of the disk and 85\% of the network throughput, and about 16 MiB of RAM.
ProvBPF has the highest overhead on \textit{postmark} and \textit{shbm} (299\% and 22\%). On \textit{httperf}, CamFlow reaches 4855\% overhead, 6\% throughput, and a median of 186 MiB. ConProv uses the most RAM on \textit{postmark} and \textit{shbm}, about 35 MiB.}
\end{figure*}

\subsection{Portability}
\label{sec:eval_portability}

We evaluate the portability of each \textit{system} across the kernels of current Ubuntu LTS releases (22.04, 24.04, and 26.04, with kernels v5.15, v6.8, and v7.0).
For eBPF-based \textit{systems}, we verify the availability of every eBPF feature they rely on in addition to the attachment symbols included in their \textit{capture models}; for non-eBPF \textit{systems}, we check only attachment symbols.
Table~\ref{tab:eval_portability} shows that all eBPF features are available on every evaluated kernel, with one exception: \provbpf relies on three map types absent from v5.15 (e.g., the bloom filter map).
This confirms eBPF's maturity as an alternative to kernel modules for \textit{capture systems}.

\newcommand{\patchmark}{\textsuperscript{\textbf{\dag}}}
\begin{table}[h!]
\centering
\caption{Availability on \textit{amd64}/\textit{generic} kernels of attachment symbols (LSM hooks or syscalls) and eBPF features (helpers, maps, program types).
\cmarkg{}: all available; \cross{}: partial (available/total). Those marked with \patchmark{} need a kernel patch.}
\label{tab:eval_portability}
\setlength{\tabcolsep}{1.5pt}
\setlength{\fboxsep}{2pt}
\begin{tabular*}{\linewidth}{@{\extracolsep{\fill}}cl c c c c@{}}
\toprule
capture means&\textit{system} & location & v5.15 & v6.8 & v7.0\\
\midrule
\multirow{4}{*}{eBPF}&\recap& LSM     & \cmarkg{}              & \cmarkg{}              & \cmarkg{} \\
&\conprov  & LSM     & \cmarkg{}              & \cmarkg{}              & \cmarkg{} \\
&\provbpf\patchmark  & LSM     & \cross{}\ maps 4/7    & \cmarkg{}              & \cmarkg{} \\
&eAudit   & syscall & \cmarkg{}              & \cmarkg{}              & \cmarkg{} \\
\midrule
custom LSM& \camflow\patchmark & LSM     & \multicolumn{3}{c}{\cross{}\ 61/68 LSM hooks}\\
\midrule
auditd&\nametoolTRACE    & syscall & \cmarkg{}              & \cmarkg{}              & \cmarkg{} \\
\bottomrule
\end{tabular*}
\end{table}

Regarding attachment symbols, the \textit{capture models} of the eBPF \textit{LSM-based systems} (\conprov, \provbpf, and \recap) rely only on hooks present in all three kernels, confirming LSM portability.
\camflow's does not: 7 of its 68 hooks come from its kernel patch and are absent from every mainline version, a structural limitation unrelated to kernel evolution.
eAudit and \nametoolTRACE likewise use only syscalls present on all three kernels.
\camflow and \provbpf further require a patched kernel: \camflow adds LSM hooks to cover all information flows, and \provbpf adds eBPF object-local storage for more kernel object types to identify them uniquely.


\subsection{Overhead}
\label{sec:eval_performance}

We quantify the performance overhead with three benchmarks from the eAudit evaluation suite~\cite{sekar_eaudit_2024}, each saturating a different subsystem: i)~\textit{postmark}, 80k file transactions (create, delete, read, append) over 4{.}5k files; ii)~\textit{httperf}, 50k HTTP GET requests to a local nginx server; and iii)~\textit{shbm}, 12k \texttt{echo} invocations.
Split across 12 threads, every benchmark runs on its \textit{system}'s VM in 10 paired rounds, with capture disabled (the baseline) then enabled.
Fig.~\ref{fig:evaluation_runtimecost} compares the four \textit{LSM-based systems}, each against its own baseline: a)~CPU time; b)~throughput in MiB/s (disk for \textit{postmark}, network for \textit{httperf}); and c)~RAM usage, sampled every second from its cgroup.

\recap's overhead is among the lowest: about 25\% on \textit{postmark} and \textit{httperf}, and 6.8\% on \textit{shbm}.
It retains 80\% of the baseline disk throughput and 85\% of the network throughput.
\conprov (23.2\% on \textit{postmark}, 6.4\% on \textit{shbm}) and \camflow (4.5\% on \textit{shbm}) are cheaper there only because they miss most records (\S~\ref{sec:eval_data_loss}).
Otherwise, \conprov's ESV and costly \texttt{file\_permission} hook (omitted by \recap) make it expensive despite its compact \textit{capture model}.
\provbpf has the highest overhead on \textit{postmark} and \textit{shbm} (299\% and 22.4\%), despite SSV, as it instruments high-frequency hooks.
\camflow models every network packet and its content as separate nodes, which is costly under heavy network load.
On \textit{httperf}, this triggers many retransmissions and a 4855\% overhead (${\leq}60\%$ for the others), dropping its throughput to 6\% of its baseline.

\recap's RAM footprint is small and stable, around 16\,MiB on all three benchmarks.
Only \provbpf (on \textit{httperf} and \textit{shbm}) and \camflow (on \textit{shbm}) use clearly less.
\conprov uses the most on \textit{postmark} and \textit{shbm}, and \camflow on \textit{httperf}, where its median reaches 186\,MiB (\conprov: 35, \provbpf: 9\,MiB).

\subsection{Data Loss}
\label{sec:eval_data_loss}

These benchmarks deliberately saturate the host, so every \textit{system} loses records (incomplete graphs) when its transport buffer (e.g., eBPF ring buffer) overflows.
The loss depends on the volume the \textit{capture model} emits and on the buffer, whose size varies widely across \textit{systems}: \provbpf, \recap, and \conprov each share one buffer across CPUs (256\,KiB, 4\,MiB, and 16\,MiB resp.), whereas \camflow uses a 128\,MiB buffer per CPU.
\provbpf's small buffer fits its intended use case, capturing selected containers (\S~\ref{sec:related_work}) rather than the whole host: our host-wide benchmarks far exceed the load it targets, partly explaining its loss.
For fairness, we patch the other \textit{systems} (\toolmarkerempty{camflowcolor}{circle}\,\toolmarkerempty{provbpfcolor}{rectangle}\,\toolmarkerempty{conprovcolor}{diamond}) to use \recap's single shared 4\,MiB buffer (and fix a \provbpf bug, see below).
We rerun the benchmarks, varying i)~the number of threads (set to 12 in \S~\ref{sec:eval_performance}) and ii)~a slowdown factor stretching each run over a proportionally longer window.
We estimate loss by counting distinct witness edges (\textit{postmark} opens, \textit{httperf} connects, \textit{shbm} clones) against the ground truth.

\begin{figure}[ht!]
\centering
\includegraphics[width=\linewidth]{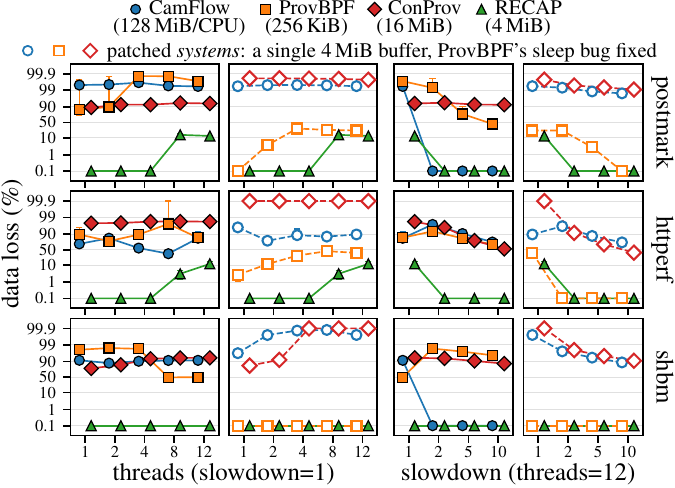}
\caption{Estimated data loss (\%, logit scale) by thread count and slowdown factor. Per sweep, left panels show the four \textit{systems} with default buffers (\protect\toolmarker{camflowcolor}{circle}\,\protect\toolmarker{provbpfcolor}{rectangle}\,\protect\toolmarker{conprovcolor}{diamond}\,\protect\toolmarker{recapcolor}{regular polygon, regular polygon sides=3}); right panels, \protect\recap against the others patched to use its buffer (\protect\toolmarkerempty{camflowcolor}{circle}\,\protect\toolmarkerempty{provbpfcolor}{rectangle}\,\protect\toolmarkerempty{conprovcolor}{diamond}).}
\Description{Line plots of estimated data loss (logit scale, 0.1\% to 99.9\%), one row per benchmark (\textit{postmark}, \textit{httperf}, \textit{shbm}). Columns sweep the threads (1 to 12, no slowdown) and the slowdown (1 to 10 times, 12 threads), first with default buffers (CamFlow 128 MiB per CPU, ProvBPF 256 KiB, ConProv 16 MiB, RECAP 4 MiB), then with the others patched to RECAP's single 4 MiB buffer and ProvBPF's sleep bug fixed.
With default buffers, CamFlow, ProvBPF, and ConProv mostly lose 50\% to 99\%, though CamFlow loses almost nothing once \textit{postmark} and \textit{shbm} are slowed down. RECAP loses nothing up to four threads or from a 2 times slowdown, and at most about 15\% at 8 and 12 threads.
Patched, ProvBPF loses no \textit{shbm} record and far less elsewhere, while ConProv loses over 99\% flat-out.}
\label{fig:evaluation_dataloss}
\end{figure}

With default buffers (Fig.~\ref{fig:evaluation_dataloss}, left panels), a lighter load (fewer threads or a longer window) generally lets the buffer keep pace, lowering the loss.
On every benchmark, \recap loses no record up to four threads, ${\leq}15\%$ beyond, and none from a $2\times$ slowdown on.
The others lose 49--99.7\% flat-out (12 threads, no slowdown).
\camflow recovers best, owing to its far larger buffer: on \textit{postmark} and \textit{shbm}, a $2\times$ slowdown cuts its loss from over 91\% to zero, but not on \textit{httperf}, as it models every packet (see \S~\ref{sec:eval_performance}).
\conprov loses the most despite its 16\,MiB buffer: slowing down helps notably only on \textit{httperf} (from 98\% to 53\% at $10\times$ slowdown), and on \textit{postmark} it misses ${>}89\%$ of files at any rate, as it never registers \texttt{tmpfs} inodes, a limit of its \textit{capture model}.
\provbpf inverts the trend on \textit{shbm}: its loss rises as the load drops, from 49\% at 12 threads to 98\% at 1 thread or under a $2\times$ slowdown.
The cause is a bug we found in its daemon (and reported), which sleeps one second whenever it finds the buffer empty: a flat-out load never empties it, but the slower the workload, the more often it ``naps,'' losing records.

Equal 4\,MiB buffers (right panels) show that \recap's lower loss does not stem from its buffer.
\camflowpatched no longer recovers when slowed down, still losing 89--98\% at $10\times$, and \conprovpatched loses over 99\% flat-out.
Without the sleep, \provbpfpatched loses no \textit{shbm} record in any setting, and its $16\times$ larger buffer cuts its flat-out \textit{postmark} loss from 99.7\% to 24\%.
Averaged over all settings, \recap loses 1.8\%, against 9.9\% for \provbpfpatched and 94\% for \camflowpatched and \conprovpatched.



\section{Evaluating the Provenance Graphs}
\label{sec:eval_sec}
We evaluate the graphs that the four \textit{LSM-based systems} capture during benign and malicious activity.
We first assess their soundness and size, then whether they help or hinder the two primary security use cases of provenance:
i)~PIDSs, which learn benign behavior from the graph to detect malicious activities as deviations from it, and
ii)~forensic analysis, where analysts examine graphs to hunt known threats or reconstruct an attack's impact.
Existing datasets (e.g., DARPA E3~\cite{darpa_tc_e3}) only cover a limited set of syscalls, which does not give us the freedom to transform them to represent different \textit{capture models} (\RQ{2}) or ways to model the graph (\RQ{3}).

The benign activity consists of 12 scenarios (as in \S~\ref{sec:graphmodel_motivation}), each representing a tool a production server could use. We run each scenario 10 times for 10 minutes, stochastically triggering independent steps of its workload (e.g., sending an email for the opensmtpd scenario), totaling 120 benign graphs, captured by each \textit{system}.
We then exploit 21 CVEs, each within one scenario, preceded and followed by 1~minute of its benign activity, totaling 21 malicious graphs per \textit{system}.
We drew them from the Cage4Deno~\cite{abbadini_cage4deno_2023} (a kernel-level sandbox benchmark) and ImageTragick~\cite{imagetragick} corpora, plus four other CVEs (Appendix~\ref{sec:appendix_evaluation_cve}).
They span diverse tools and impacts (e.g., RCE), date from 2016 to 2026, and score 3.3--9.9 on CVSSv3. We reproduce each with public exploits in a DECRET~\cite{parssegny:hal-05429244} Docker container.

This activity is far lighter than the benchmarks of \S~\ref{sec:evaluation}: the scenarios create $220\times$, $300\times$, and $100\times$ fewer tasks, files, and sockets per second than \textit{shbm}, \textit{postmark}, and \textit{httperf} at a $2\times$ slowdown, where \recap loses no record (\S~\ref{sec:eval_data_loss}).
We thus assume \recap loses none here and use its graphs as ground truth to estimate the other \textit{systems}' loss (\S~\ref{sec:eval_graph_size}).
We keep their default buffers (\toolmarker{camflowcolor}{circle}\,\toolmarker{provbpfcolor}{rectangle}\,\toolmarker{conprovcolor}{diamond}), not the patched ones of \S~\ref{sec:eval_data_loss} (\protect\toolmarkerempty{camflowcolor}{circle}\,\protect\toolmarkerempty{provbpfcolor}{rectangle}\,\protect\toolmarkerempty{conprovcolor}{diamond}), to assess their graphs in practice.

\subsection{Soundness}
\label{sec:eval_soundness}
Table~\ref{tab:soundness} counts defects in each \textit{system}'s 120 benign graphs: (S1)~unnamed file and task nodes, (S2)~identifiers shared by distinct objects, (S3)~dangling edges and placeholders of never-emitted nodes.

\providecommand{\dfcell}[2]{\colorbox[HTML]{#1}{\sbox0{$00.0$\textsubscript{\fontsize{6}{7}\selectfont\textpm00.0}}\makebox[\wd0][c]{#2}}}
\begin{table}[ht!]
  \centering
  \caption{Soundness defects in the 120 benign graphs we captured with each \textit{system} (mean, std.\ dev., in \%). \protect\recap has none by design: it emits each node complete (S1) and uniquely identified (S2) before its edges, so only loss can break (S3).}
  \label{tab:soundness}
  \setlength{\tabcolsep}{3pt}
  \setlength{\fboxsep}{1.2pt}
  \resizebox{\linewidth}{!}{%
    \begin{tabular}{lccccc}
      \toprule
      & \multicolumn{2}{c}{(S1) unnamed} & (S2) reused & \multicolumn{2}{c}{(S3)}\\
      \cmidrule(lr){2-3}\cmidrule(lr){4-4}\cmidrule(lr){5-6}
      & files & tasks & identifiers & dangling edges & placeholders\\
      \midrule
      \camflow & \dfcell{F7CFCD}{$22.9$\textsubscript{\fontsize{6}{7}\selectfont\color{gray!40!black}\textpm12.3}} & \dfcell{F1A7A4}{$41.9$\textsubscript{\fontsize{6}{7}\selectfont\color{gray!40!black}\textpm20.9}} & \dfcell{FFFFFF}{$0.00$\textsubscript{\fontsize{6}{7}\selectfont\color{gray!40!black}\textpm0.00}} & \dfcell{FFFDFD}{$0.9$\textsubscript{\fontsize{6}{7}\selectfont\color{gray!40!black}\textpm1.5}} & \dfcell{FFFEFE}{$0.4$\textsubscript{\fontsize{6}{7}\selectfont\color{gray!40!black}\textpm0.7}}\\
      \provbpf & \dfcell{E65E58}{$76.8$\textsubscript{\fontsize{6}{7}\selectfont\color{gray!40!black}\textpm14.5}} & \dfcell{E24942}{$86.9$\textsubscript{\fontsize{6}{7}\selectfont\color{gray!40!black}\textpm26.1}} & \dfcell{FFFFFF}{$0.00$\textsubscript{\fontsize{6}{7}\selectfont\color{gray!40!black}\textpm0.00}} & \dfcell{E7645F}{$73.6$\textsubscript{\fontsize{6}{7}\selectfont\color{gray!40!black}\textpm5.2}} & \dfcell{EA7B77}{$62.7$\textsubscript{\fontsize{6}{7}\selectfont\color{gray!40!black}\textpm1.9}}\\
      \conprov & \dfcell{E86F6A}{$68.5$\textsubscript{\fontsize{6}{7}\selectfont\color{gray!40!black}\textpm9.9}} & \dfcell{FFFFFF}{$0.00$\textsubscript{\fontsize{6}{7}\selectfont\color{gray!40!black}\textpm0.00}} & \dfcell{FFFFFF}{$0.05$\textsubscript{\fontsize{6}{7}\selectfont\color{gray!40!black}\textpm0.05}} & \dfcell{F2ACA9}{$39.4$\textsubscript{\fontsize{6}{7}\selectfont\color{gray!40!black}\textpm7.7}} & \dfcell{F7CBC9}{$24.7$\textsubscript{\fontsize{6}{7}\selectfont\color{gray!40!black}\textpm4.1}}\\
      \bottomrule
  \end{tabular}}
\end{table}

(S1) and (S2) stem from design flaws.
All three \textit{systems} emit nodes at LSM hooks firing before the object is initialized (\S~\ref{sec:motivation_state}): all leave files unnamed, and \camflow and \provbpf also leave tasks unnamed.
ESV only partly mitigates this for \camflow and \conprov by linking each incomplete node to its later versions.
On average, \camflow, \provbpf, and \conprov leave 22.9\%, 76.8\%, and 68.5\% of files unnamed, and the first two 41.9\% and 86.9\% of tasks.
\conprov names all tasks by complementing its LSM hooks with a tracepoint on \texttt{clone}.
Only \conprov conflates objects (0.05\% of identifiers), identifying them by volatile attributes (\S~\ref{sec:motivation_unique_id}), whereas the other two draw UUIDs from an atomic counter.

(S3) can indicate loss but does not measure it, as it depends on how each \textit{system} emits records: \camflow loses nodes together with their edges, leaving
few dangling edges (0.9\%) and placeholder nodes (0.4\%) despite considerable loss, whereas \provbpf and \conprov lose nodes independently of their edges, hence far more dangling edges (73.6\% and 39.4\%) and placeholder nodes (62.7\% and 24.7\%), though all three lose records (\S~\ref{sec:eval_graph_size}).
(S3) can also stem from a faulty implementation: \provbpf's edges reference link inodes and process memory nodes it never emits, for unknown reasons.

\subsection{Provenance Graph Size}
\label{sec:eval_graph_size}
Fig.~\ref{fig:provenance_graphsize} shows the average size of the 120 benign graphs (growth rate over time in Appendix~\ref{sec:appendix_eval_graph_size}).
Assuming records are lost at the same rate as witness events, \camflow, \provbpf, and \conprov lose an estimated 30\%, 32\%, and 55\% of their graphs (in grey).

\begin{figure}[ht!]
\centering
\includegraphics[width=\linewidth]{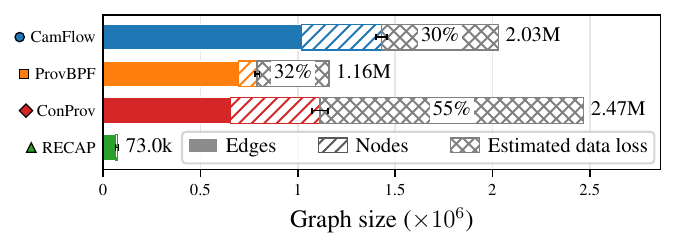}
\caption{Avg.\ size of each \textit{system}'s 120 benign graphs (ten 10-minute runs per scenario), with estimated loss.}
\Description{Horizontal stacked bars of the average number of records after 10 minutes, as edges and nodes, extended by the estimated lost records (grey).
CamFlow captures 1.43 million records (2.03 million with its 30\% estimated loss), ProvBPF 0.79 million (1.16 million, 32\%), ConProv 1.11 million (2.47 million, 55\%), and RECAP 73 thousand, losing none.}
\label{fig:provenance_graphsize}
\end{figure}

\recap produces by far the smallest graphs (73k records), $11$--$20\times$ smaller than the others', and up to $34\times$ with their estimated loss.
Unlike the others, \recap's \textit{capture model} (\RQ{2}) omits redundant and high-volume hooks (\S~\ref{sec:modeled_edges}) and folds several node types into attributes (\S~\ref{sec:modeled_nodes}), yet covers more events than \provbpf and \conprov (Table~\ref{tab:coverage_matrix}); these node types and their edges alone make up 35\% of the others' records.
\S~\ref{sec:ablation} isolates each choice's share.

\subsection{PIDS Use Case}
\label{sec:eval_sec_pids}

We assess whether each \textit{capture system}'s graph retains enough signal for a PIDS to learn nominal behavior and detect attacks.

\subsubsection{Evaluation Methodology}


\custompar{Methods}
We consider four state-of-the-art PIDSs covering different aspects of behavior modeling: events, node relationships, and temporal evolution.
The four models are implemented in \textsc{PIDSMaker}~v4.0.0~\cite{pidsmaker}, an open-source framework with a common experimental pipeline, which we adapt to read graphs from the four \textit{capture systems}.

\begin{description}[align=left, leftmargin=1em]
\item[\textbf{\textsc{Magic}~{\normalfont\cite{jia2024magic}}:}]
A graph-based model that focuses on individual nodes, each represented by its type and the topology of its local directed neighborhood, aggregating the types of nearby nodes over adjacent edges.
It ignores edge types and timestamps.

\item[\textbf{\textsc{Velox}~{\normalfont\cite{bilot2025sometimes}}:}]
An embedding-based model that focuses on individual directed edges.
Each edge is represented by the attributes of its source and destination nodes and by its own type.
It ignores surrounding nodes and edges.

\item[\textbf{\textsc{Orthrus}~{\normalfont\cite{jiang2025orthrus}}:}]
Like \textsc{Velox}, but also considers the nodes and edges around both endpoints.

\item[\textbf{\textsc{Kairos}~{\normalfont\cite{cheng2024kairos}}:}]
Like \textsc{Velox}, but also considers, for each endpoint, the order and timing of a fixed number of recent edges leading to it.
Compared to \textsc{Orthrus}, it focuses on how endpoints' behaviors evolve rather than their surrounding topology.
\end{description}





\custompar{Dataset and metrics}
We use the dataset introduced above to compare the four \textit{capture systems}, applying the same split to each.
The 120 benign graphs comprise 10 captures of each of 12 scenarios. To avoid leakage, all captures of a scenario stay in the same split: 8 scenarios (80 graphs, 66.7\%) for training, 1 (10 graphs, 8.3\%) for validation, and 3 (30 graphs, 25\%) for testing.
We add the 21 CVE exploit graphs to the test set, yielding 51 test graphs.
Performance is measured at the node level using Attack Detection Precision (ADP), a metric defined by \textsc{PIDSMaker}~\cite{pidsmaker} that rewards a PIDS for identifying at least one node involved in each of the 21 attacks and penalizes benign nodes reported as suspicious.
A high ADP lets analysts find more distinct attacks while reviewing fewer false alerts. Other metrics are in Appendix~\ref{sec:appendix_eval_pids}.

\begin{table}[t]
\centering
\caption{Mean ADP ± standard deviation over five seeds.
}
\label{tab:adp-mean-std}
\setlength{\tabcolsep}{1.5pt}
\setlength{\fboxsep}{2pt}

\newcommand{\adpcell}[3]{%
\colorbox[HTML]{#1}{%
$#2$\textsubscript{\fontsize{6}{7}\selectfont\color{gray!40!black}\textpm#3}%
}%
}

\begin{tabular}{lcccc}
\toprule
PIDS & \camflow & \provbpf & \conprov & \recap \\
\midrule
\textsc{Magic}
& \adpcell{FAFCFD}{0.054}{0.021}
& \adpcell{E4EFF6}{0.149}{0.149}
& \adpcell{EEF5FA}{0.105}{0.054}
& \adpcell{4F94C7}{0.788}{0.033} \\

\textsc{Velox}
& \adpcell{FFFFFF}{0.035}{0.006}
& \adpcell{C3DAEC}{0.292}{0.015}
& \adpcell{FFFFFF}{0.033}{0.005}
& \adpcell{3182BD}{0.916}{0.023} \\

\textsc{Orthrus}
& \adpcell{FCFDFE}{0.044}{0.007}
& \adpcell{EBF3F9}{0.117}{0.034}
& \adpcell{FEFFFF}{0.036}{0.012}
& \adpcell{3E8AC1}{0.862}{0.007} \\

\textsc{Kairos}
& \adpcell{FAFCFE}{0.053}{0.016}
& \adpcell{D7E7F2}{0.204}{0.004}
& \adpcell{F7FAFC}{0.068}{0.002}
& \adpcell{3182BD}{0.918}{0.014} \\
\midrule
avg. & 0.046 & 0.190 & 0.060 & 0.871 \\
\bottomrule
\end{tabular}
\end{table}

\custompar{Training methodology}

We perform hyperparameter optimization (HPO) separately for each PIDS--\textit{capture system} pair using Successive Halving (SHA)~\cite{pmlr-v28-karnin13}.
HPO tests candidate combinations of hyperparameter values (e.g., of learning rate, weight decay, and model dimension) and keeps the best one.
SHA evaluates them over successive stages, each time selecting the best-performing combinations and progressively increasing the number of epochs.
Following the methodology used by Bilot et al.~\cite{bilot2025sometimes}, we use ADP as our selection metric.
For fairness, we apply the same HPO setup to all \textit{capture systems} for a given method, determined by the largest number of combinations that every \textit{capture system} could test in our 600 GPU-hour budget.
The search consists of three SHA stages with eight, four, and three candidate combinations, respectively ($8 \rightarrow 4 \rightarrow 3$).
After HPO selects the best hyperparameters for each PIDS--\textit{capture system} pair, we repeat training and evaluation with four other seeds under the same hyperparameters, data splits, and epochs. Table~\ref{tab:adp-mean-std} reports the five-run mean and standard deviation.

\subsubsection{Performance Analysis}



On average, PIDSs trained on \recap achieve the highest ADP, followed by those trained on \provbpf as a distant second.
\camflow and \conprov seemingly do not provide enough information for the PIDSs to learn normal behavior or set a detection threshold.
On \recap, all four PIDSs achieve $7.6$--$13.1\times$ their respective mean ADP on the other three \textit{systems}, with \textsc{Orthrus} having the largest gains.

While it is difficult to reliably attribute these performance discrepancies to exact causes, multiple choices probably compound to explain this ranking.
For instance, our performance results (Table~\ref{tab:adp-mean-std}) are strongly correlated with data loss (\S~\ref{sec:eval_data_loss}), suggesting that the resulting lack of soundness hinders detection performance.
Likewise, \provbpf uses the closest LSM selection to \recap's fully \textit{qualified model}, whereas \conprov's 9 LSM hooks would miss information, and \camflow's exhaustive capture of the information flow might generate too much noise.
Stability, a known PIDS issue~\cite{bilot2025sometimes}, does not seem significantly impacted by the \textit{capture systems} but rather by the models themselves; e.g., \textsc{Magic} systematically has the highest variance across all \textit{systems}.

\subsubsection{Impact of Information Density}

Table~\ref{tab:pids-cost} compares the computational cost of the experiment for each PIDS--\textit{system} pair (breakdown in Appendix~\ref{sec:appendix_eval_pids}).
Methods trained on \recap have the shortest runtimes (32.1--92.3 minutes) and lowest RAM usage (7.2--13.8\,GiB).
Against the cheapest other \textit{system}, the process is $5$--$11\times$ faster and uses $2$--$9\times$ less RAM thanks to \recap's smaller graphs.
This smaller footprint would make retraining more practical, allowing to cope with data drift in a deployment setting.

\begin{table}[t]
\centering
\caption{Maximum runtime (minutes) and peak RAM (GiB) across five seeds.}
\label{tab:pids-cost}
\setlength{\tabcolsep}{1.5pt}
\setlength{\fboxsep}{2pt}
\newcommand{\costcell}[3]{\cellcolor[HTML]{#1}{\textcolor{#2}{#3}}}
\begin{tabular}{l*{8}{c}}
\toprule
PIDS & \multicolumn{2}{c}{\camflow} & \multicolumn{2}{c}{\provbpf} & \multicolumn{2}{c}{\conprov} & \multicolumn{2}{c}{\recap}\\
\cmidrule(lr){2-3}\cmidrule(lr){4-5}\cmidrule(lr){6-7}\cmidrule(lr){8-9}
& min. & GiB & min. & GiB & min. & GiB & min. & GiB\\
\midrule
\textsc{Magic}&\costcell{FC4D2A}{white}{397}&\costcell{B20026}{white}{186.3}&\costcell{FEAB49}{black}{160}&\costcell{E51E1D}{white}{105.3}&\costcell{FC5B2E}{black}{354}&\costcell{E2191C}{white}{110.6}&\costcell{FFFFCC}{black}{32.1}&\costcell{FFEA9B}{black}{12.1}\\
\textsc{Velox}&\costcell{E8241F}{white}{591}&\costcell{FC4F2A}{white}{68.9}&\costcell{FC592D}{black}{363}&\costcell{FECA66}{black}{21.3}&\costcell{E51E1D}{white}{630}&\costcell{DA141E}{white}{121.5}&\costcell{FFEEA3}{black}{52.0}&\costcell{FFF0A7}{black}{10.7}\\
\textsc{Orthrus}&\costcell{D10E21}{white}{816}&\costcell{F94828}{white}{73.0}&\costcell{E41C1D}{white}{632}&\costcell{FECA66}{black}{21.2}&\costcell{E7231E}{white}{597}&\costcell{EF3323}{white}{87.4}&\costcell{FFE998}{black}{58.6}&\costcell{FFFFCC}{black}{7.2}\\
\textsc{Kairos}&\costcell{800026}{white}{1779}&\costcell{800026}{white}{271.8}&\costcell{C00225}{white}{1037}&\costcell{FA4A29}{white}{71.9}&\costcell{B20026}{white}{1177}&\costcell{9F0026}{white}{215.0}&\costcell{FED572}{black}{92.3}&\costcell{FFE58F}{black}{13.8}\\
\bottomrule
\end{tabular}
\end{table}

\subsection{Forensics Use Case}
\label{sec:eval_sec_forensics}
We examine each attack with forensic queries to pinpoint where and how each \textit{system}'s graphs hinder the detection.
To do so, we index each \textit{system}'s 21 malicious and 120 benign graphs in a LadybugDB~\cite{ladybugdb} graph database.
For each of the 21 CVE exploits, we propose a signature that describes how the attack behaves (e.g., for CVE-2020-7247, the \texttt{mail.local} process executes an unrelated program), and that is specific enough to raise no false positive (FP), i.e., to match neither a benign graph nor another attack's graph.
Because the four \textit{systems} differ in data model or versioning, each signature becomes four queries, 84 in total.
To limit the authors' bias, we delegate this translation to an LLM (Claude Opus 5.5), which writes each query into the Cypher language~\cite{cypherquerylang}; we then verify them manually.
An exploit is thus identified only if the graph lets its signature be expressed without any FP.

\providecommand{\cvecell}[2]{\colorbox[HTML]{#1}{$#2$}}
\begin{table}[ht!]
\caption{Query-based detection performance.}
\label{tab:forensics_comparison}
\newcommand{\dev}[1]{{\color{gray!40!black}$\pm{}#1$}}
\newcommand{\z}{{\color{gray}0}}
\setlength{\tabcolsep}{1pt}
\setlength{\fboxsep}{2pt}
\begin{tabular*}{\linewidth}{@{}c@{\hspace{2pt}}l@{\extracolsep{\fill}}c@{\extracolsep{0pt}\hspace{6pt}}c@{\hspace{6pt}}c@{\hspace{6pt}}c@{}}
\toprule
\multicolumn{2}{@{}l}{}&\camflow&\provbpf&\conprov&\recap\\
\midrule
\multicolumn{2}{@{}l}{identifiable CVEs}&\cvecell{B7D3E8}{7/21}&\cvecell{FFFFFF}{0/21}&\cvecell{ADCDE5}{8/21}&\cvecell{3182BD}{20/21}\\
\midrule
\multirow{3}{*}{\rotatebox[origin=c]{90}{failure}}&uncovered event &2&2&4&1\\
&uncovered object&0&2&2&0\\
&unsound graph &12&17&7&0\\
\midrule
\multicolumn{2}{@{}l}{query time (ms)}&69.5\dev{4.2}&17.0\dev{0.6}&15.1\dev{0.6}&8.6\dev{0.4}\\
\bottomrule
\end{tabular*}
\end{table}

\recap's graphs let us identify 20 of 21 CVE exploits (Table~\ref{tab:forensics_comparison}), versus 8 for \conprov, 7 for \camflow, and 0 for \provbpf ($4\times$ more on average).
We attribute every failure to a specific gap, not a miswritten query (per CVE in Appendix~\ref{sec:appendix_eval_forensics}): either an incomplete \textit{capture model} (missing an event or object) or an unsound graph (incomplete, missing, or collapsed nodes, \S~\ref{sec:eval_soundness}).
An unsound graph blocks the query before revealing whether its event was covered, so coverage gaps, the minority, are only a lower bound.

Of all 49 failing signatures, unsound graphs cause 36 (73\%): 12 on \camflow's (due to S1 \& S3), 17 on \provbpf's (due to S1 \& S3), and 7 on \conprov's (due to S1, S2 \& S3).
The other 13 stem from \textit{capture model} gaps, mostly shared: \provbpf and \conprov record no \texttt{argv} node (2 failures each), \conprov also misses an unlink and a write to \texttt{/etc}, and all three miss the same two signal events.
The first is a kill signal, which \camflow instruments but leaves unhandled (\S~\ref{sec:eval_coverage}) and \recap captures.
The second is sent by the kernel itself on an invalid memory access: as no LSM hook mediates it, \recap misses it too, a limit we discuss in \S~\ref{sec:eval_sec_discussion}.

\recap also runs queries up to $8.1\times$ faster (8.6 vs.\ 15.1--69.5\,ms), mostly due to its graph size and state versioning approach.
Though also using SSV, \provbpf is slower: its incomplete task nodes (S1) force retracing process names (5.2 traversals per signature vs.\ 1.8).

\section{Ablation Study}
\label{sec:ablation}

\S~\ref{sec:evaluation} and \S~\ref{sec:eval_sec} show that \recap outperforms the other \textit{systems}, but leave \RQ{2} and \RQ{3} open: these \textit{systems} differ in their \textit{capture model} and their state versioning approach (SSV for \recap and \provbpf, ESV for \camflow and \conprov).
Their unsound and lossy graphs mask both effects.
We thus rerun our experiments to compare four variants of \recap: \recapssv is the default state representation, while \recapesv and \recappoi adopt \camflow's ESV and the unversioned POI of \nametoolTRACE and \nametoolCLARION (\RQ{3}); \recapextended restores the 13 LSM hooks we excluded as costly and redundant (generic inode access) or marginally relevant (attribute accesses, deallocation) in \S~\ref{sec:modeled_edges} (\RQ{2}).
All variations keep \recap's soundness guarantees.

On the same benign activity as in \S~\ref{sec:eval_sec}, \recapesv and \recapextended produce larger graphs than \recapssv (73k records): \recapesv versions objects at every interaction, doubling the nodes (117k records, $1.6\times$), whereas \recapextended's extra hooks mostly record repeated accesses to existing objects, multiplying the edges by $7.3$ (476k records, $6.5\times$).
This raises their overhead (resp. 29--41\% and 48--113\%, against \recapssv's 7--25\%) and data loss (resp. 6.6\% and 6.7\% on average, against 1.8\%).
\recappoi's graphs are only 2\% smaller but lose state changes (\S~\ref{sec:ablation_forensics}).

\subsection{PIDS Use Case}
\label{sec:ablation_pids}

\begin{figure}[b]
\centering
\includegraphics[width=\columnwidth]{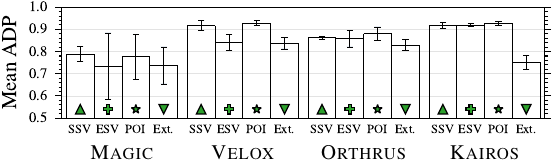}
\caption{Detection performance by capture variant.}
\label{fig:pids-ablation-tradeoff}
\Description{Bar chart of mean ADP (0.5 to 1.0, with standard-deviation error bars) of RECAP's SSV, ESV, POI, and Ext variants, per PIDS (Magic, Velox, Orthrus, Kairos).}
\end{figure}

We assess how the \textit{capture model} and object versioning affect attack detection.
For each PIDS, we tune the hyperparameters separately on each of the three
variants using the HPO procedure described in \S~\ref{sec:eval_sec_pids}.
Fig.~\ref{fig:pids-ablation-tradeoff} shows the resulting mean ADP over five seeds.

Restoring the 13 high-volume hooks in \recapextended does not improve mean ADP for any of the four PIDSs (\RQ{2}).
On the contrary, \textsc{Kairos} is negatively impacted by this additional noise.
Since it relies on a history of recent edges, the extended \textit{capture model} can saturate this history, making later stages of the attack harder to detect.

State versioning seems to have little impact on context-aware edge prediction models, such as \textsc{Orthrus} or \textsc{Kairos}.
\textsc{Magic} and \textsc{Velox}, on the other hand, are negatively impacted by \recapesv.
Its bigger graphs probably generate too much noise for models where nodes influence decisions the most.
This is exacerbated for \textsc{Magic}, whose high variance on \recapesv is likely due to the varying neighborhoods depending on the seed.

Although \recappoi gives the highest mean ADP for three of the four PIDSs, its advantage over \recapssv is always small.
Detection alone thus gives little reason to prefer either approach.


\subsection{Forensics Use Case}
\label{sec:ablation_forensics}
\recapesv and \recapextended let us identify the same 20 of 21 CVE exploits as \recapssv, with the same signatures (Appendix~\ref{sec:appendix_eval_forensics}), but their larger graphs make queries more complex and slower: 11.4\,ms (\recapesv) and 45.5\,ms (\recapextended) on average, against 8.6\,ms for \recapssv.
Under ESV, the edges of a task spread over a chain of its versions, so the 10 signatures joining two of its edges (e.g., the task that executes \texttt{convert} then opens \texttt{/etc/passwd}) must first join these versions on their UUID.
Under \recapextended, each query scans $7.3\times$ more edges.
\recappoi identifies the same 20 exploits about as fast since it has slightly fewer nodes, but more edges per node.

Our short exploits rarely depend on state changes.
Only CVE-2021-3156's does, as it escalates privileges.
\recappoi still matches it as a task that executes \texttt{sudo}, changes its UID, then executes a shell.
Longer attacks would depend more on such changes, which \recappoi does not version: queries must instead inspect an object's edges and order them by timestamp to infer when its state changed, which is costlier than matching a version.

\section{Discussion and Future Work}
\label{sec:eval_sec_discussion}

We now revisit \RQ{2} and \RQ{3}.
Capturing too little hurts: \textit{capture model} gaps cause at least 13 of the 49 failing signatures (\S~\ref{sec:eval_sec_forensics}).
Capturing more does not help: the 13 high-volume hooks we exclude add cost, identify no new exploit, and lower mean ADP by 0.082 (\S~\ref{sec:ablation}).
Even with them, \recapextended's graphs remain $1.7$--$3\times$ smaller than the others' ($8$--$40\times$ fewer nodes, $1.4$--$2.2\times$ fewer edges), likely owing to folding node types into attributes (not ablated) and the hooks we still omit.
Unlike prior work, which prunes or compresses graphs after capture~\cite{liu2026effectively,taylor2020towards,ipmes}, ours are concise by construction.

\begin{rqanswer}{2}
For the use cases we evaluate, security-oriented provenance is achievable on unpatched kernels without tracking all information flows, by capturing a \textit{qualified} subset of portable LSM hooks covering essential causal events.
The high-volume hooks we exclude add cost and noise but aid neither use case.
\end{rqanswer}

Versioning matters less to \recap's conciseness than its \textit{capture model}: ESV enlarges its graphs $1.6\times$, the 13 excluded hooks $6.5\times$ (\S~\ref{sec:ablation}).
Yet the two compound, as ESV versions every recorded interaction: it inflates \camflow's broader \textit{model} nearly $9\times$ (\S~\ref{sec:graphmodel_motivation}).
As \recapssv emits complete nodes, ESV's healing benefit for (S1) is moot (\S~\ref{sec:eval_soundness}), leaving only its costs, from overhead to lower ADP for \textsc{Magic} and \textsc{Velox} (\S~\ref{sec:ablation}).
\recappoi, conversely, is barely smaller than \recapssv and detects about as well, but loses the state changes that forensics on longer attack chains needs (\S~\ref{sec:ablation_forensics}).
Soundness needs no ablation, as the other \textit{systems} already show the cost of its absence: how they capture and identify objects causes defects (S1, S2) that \recap avoids by design (\S~\ref{sec:eval_soundness}).
Together with data loss (S3), these cause 73\% of failed forensic signatures (\S~\ref{sec:eval_sec_forensics}) and likely hinder PIDSs, which are sensitive to node attributes~\cite{guerra2026benchmarks}.

\begin{rqanswer}{3}
Nodes can use Selective State Versioning (SSV) to limit topological inflation, and be sound by identifying every object uniquely and deferring emission until nodes are complete.
\end{rqanswer}

\custompar{A reference implementation}
\recap is sound by design and more efficient than existing \textit{systems}, so it can serve as a reference implementation.
Our ablation study is a first step: varying other capture aspects on \recap would isolate their influence on downstream use cases.
Our methodology also lets the \textit{capture model} be adapted when needed, for
i)~fitting new environments, such as cloud-native ones, where user namespace creation matters;
ii)~covering events the \textit{capture LSM} misses, such as signals raised by the kernel itself (\S~\ref{sec:eval_sec_forensics}) or operations denied by discretionary access control (DAC) or another LSM, which may reveal attack attempts, with a hybrid extension adding a syscall or tracepoint, mindful of the limitations of \RQ{1}; and
iii)~revisiting the tradeoff on events we omit for their very high frequency, despite their limited security relevance (e.g., object deallocation): such omissions hide small attack steps but prevent noise that hurts downstream use cases more than these events serve them.

\custompar{Tamper resistance}
Our threat model leaves two vectors open (\S~\ref{sec:threat_model}), orthogonal to this work, with known mitigations.
First, a root attacker can kill the daemon and detach its eBPF programs (preventable by LSM hooks denying \texttt{bpf} calls and signals, e.g., in FISEL~\cite{piette:hal-05621816}), or alter stored records (authenticated streaming to an append-only remote host, e.g., in WinSeal~\cite{winseal}, would preserve emitted ones).
Second, eAudit's per-CPU caches and priority flushing~\cite{sekar_eaudit_2024}, or throttling flooders~\cite{10.1145/3830454.3846738}, would counter buffer flooding.
\custompar{Evaluation}
\recap emits JSONL for comparability with other \textit{LSM-based systems}. An eAudit-style binary format~\cite{sekar_eaudit_2024} would further reduce its overhead and data loss.
A more realistic environment, with longer multi-step attacks, would strengthen our evaluation and clarify the tradeoff between SSV and POI (\S~\ref{sec:ablation_forensics}) by showing how often use cases need what POI loses.
\custompar{OS portability}
Provenance is equally needed on Windows~\cite{liu2026effectively,yang2020uiscope,8416486} and Android~\cite{gordon_eikenberry_eden_perkins_rinard_2019,180751}; the latter builds on Linux and exposes the same LSM interface, and is thus a natural next target for \recap.

\section{Conclusion}
Security-oriented provenance remains difficult to deploy, partly because \textit{capture systems} disagree on three key design choices: where, what, and how provenance shall be captured.
Studying existing \textit{systems}, we find that some fall short on portability, soundness, and robustness.
We synthesize our findings in \nametool, a configurable reference implementation instrumenting 43 curated LSM hooks that yields sound graphs on unpatched kernels by uniquely identifying each object and emitting its node only once complete.
Against three state-of-the-art \textit{LSM-based systems}, \nametool loses less data with similar or lower overhead, and its concise graphs make PIDS-based and forensic analysis more reliable and far cheaper, hence more practical.
Our ablation study shows that the hooks we exclude and versioning objects at every interaction (ESV) inflate graphs while either degrading or not improving the security use cases we studied.



\bibliography{references_cleaned}

\ifieeeclass\appendices\else\appendix\fi
\makeatletter\setlength{\@fptop}{0pt}\setlength{\@fpbot}{0pt plus 1fil}\makeatother

\FloatBarrier

\section{Open Science}
\label{sec:open_science}
The implementation of \recap and the code reproducing every empirical experiment of this publication will be open-sourced under the GPLv2 license, and are currently available at \href{https://anonymous.4open.science/r/RECAP-BB62/README.md}{https://\allowbreak anonymous.\allowbreak 4open.\allowbreak science/\allowbreak r/\allowbreak RECAP-BB62}. The PIDS experiments (\S~\ref{sec:eval_sec_pids}) are hosted at \href{https://anonymous.4open.science/r/pids-across-capture-tools-artifact-B787/README.md}{https://\allowbreak anonymous.\allowbreak 4open.\allowbreak science/\allowbreak r/\allowbreak pids-across-capture-tools-artifact-B787}. Our dataset is published at \href{https://zenodo.org/records/24691253}{https://\allowbreak zenodo.org/\allowbreak records/\allowbreak 24691253}.

\section{Ethical Considerations}
We evaluated the ethical implications of our research~\cite{menlo} and identified no concerns. We reproduced only publicly disclosed CVEs, using public exploits. Our released dataset is synthetic, generated in an isolated environment on a fresh system without personal data.

\FloatBarrier
\section{Kernel Interface Portability}
\label{sec:appendix_portability}
\begin{figure}[ht!]
\centering
\includegraphics[width=\linewidth]{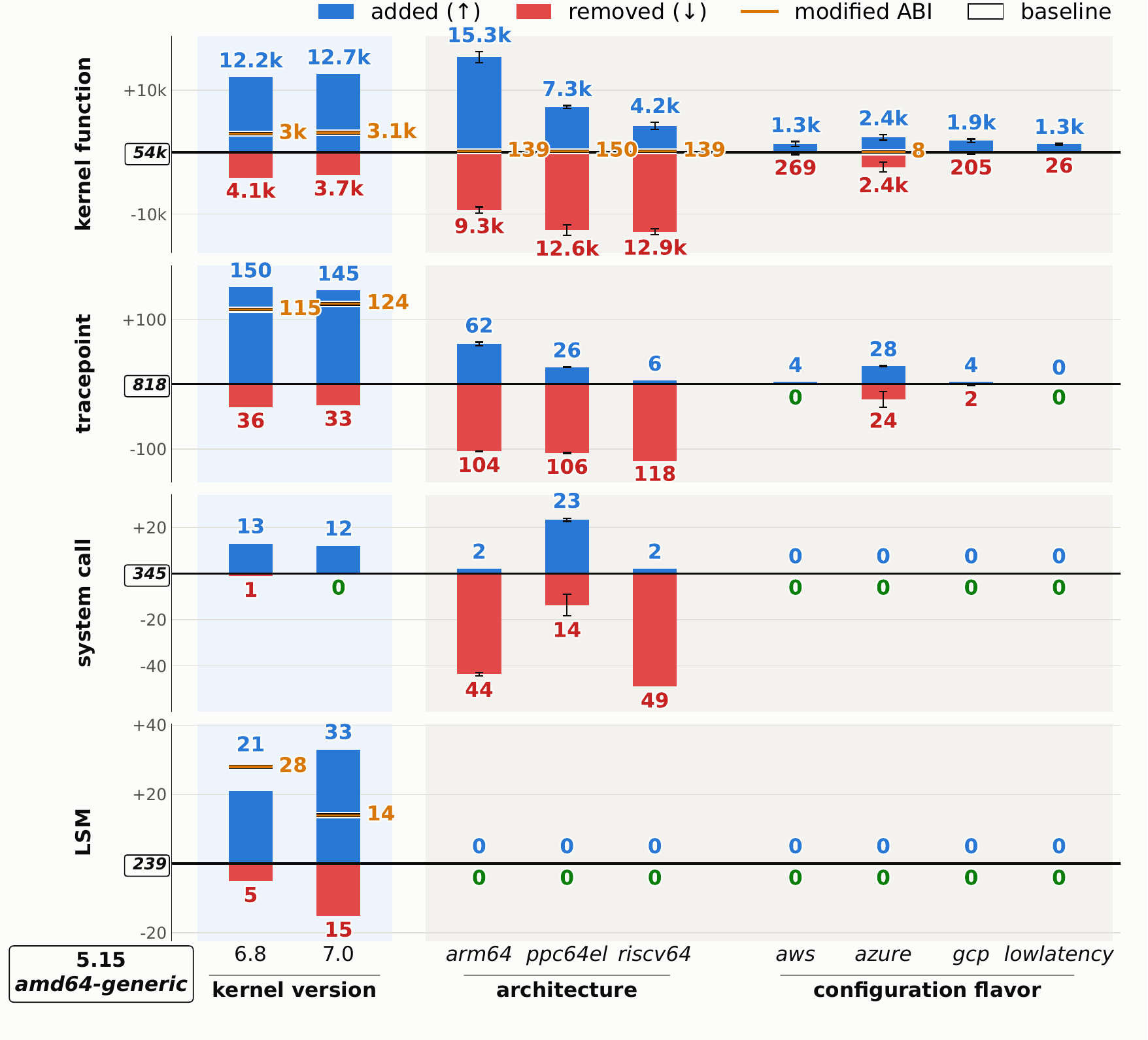}
\caption{Evolution of all kernel interfaces eBPF programs can attach to, across versions, architectures, and flavors, measured as in Fig.~\ref{fig:study_lsm_portability}.}
\Description{Same layout as the system-call and LSM-hook portability figure, for kernel functions (54k in the amd64-generic v5.15 baseline), tracepoints (818), system calls (345), and LSM hooks (239).
Kernel functions vary the most (v6.8: 12.2k added, 4.1k removed, 3k modified; 9.3k to 12.9k removed per architecture), then tracepoints (v6.8: 150 added, 36 removed, 115 modified; over 100 removed per architecture). System calls change little across versions but differ across architectures (44 and 49 removed on arm64 and riscv64). LSM hooks change only across versions.}
\label{fig:study_lsm_portability_extended}
\end{figure}

Fig.~\ref{fig:study_lsm_portability_extended} extends Fig.~\ref{fig:study_lsm_portability} (\S~\ref{sec:rq1}) with kernel functions and tracepoints, the other interfaces eBPF programs can attach to (\S~\ref{sec:related_work}).
Kernel functions are internal to the kernel and carry no stability guarantee: thousands are added, removed, or modified at each release, and thousands more differ across architectures.
Tracepoints are more stable, yet over 100 change their ABI at each release and over 100 are removed on each non-\textit{amd64} architecture, whereas LSM hooks are identical across architectures and flavors.

\FloatBarrier
\section{State Versioning Approaches}
\label{sec:appendix_versioning_approaches}
\begin{figure}[ht!]
\centering
\resizebox{\columnwidth}{!}{%
\begin{tikzpicture}[
font=\footnotesize,
proc/.style={draw, semithick, circle, minimum size=7.5mm, inner sep=0pt, fill=white},
file/.style={draw, semithick, rounded corners=1.5pt, minimum size=6.5mm, inner sep=0pt, fill=white},
arr/.style={-{Stealth[length=2.2mm]}, semithick},
ver/.style={arr, densely dashed},
elabel/.style={font=\footnotesize, fill=white, inner sep=1.5pt},
title/.style={font=\footnotesize\bfseries\itshape, anchor=south},
]
\node[title] at (1.0, 0.45) {ESV};
\node[proc] (e1) at (0, 0) {p1};
\node[proc] (e2) at (0, -1.45) {p1};
\node[proc] (e3) at (0, -2.9) {p1};
\node[file] (g1) at (2.0, 0) {f1};
\node[file] (g2) at (2.0, -1.45) {f1};
\node[file] (g3) at (2.0, -2.9) {f1};
\draw[arr] (e1) -- (g1) node[elabel, midway] {open};
\draw[arr] (e2) -- (g2) node[elabel, midway] {read};
\draw[arr] (g3) -- (e3) node[elabel, midway] {rename};
\draw[ver] (e1) -- (e2) node[elabel, midway] {version};
\draw[ver] (e2) -- (e3) node[elabel, midway] {version};
\draw[ver] (g1) -- (g2) node[elabel, midway] {version};
\draw[ver] (g2) -- (g3) node[elabel, midway] {version};
\begin{scope}[xshift=3.35cm]
\node[title] at (1.0, 0.45) {SSV};
\node[proc] (s1) at (0, -1.2) {p1};
\node[file] (t1) at (2.0, -1.2) {f1};
\node[file] (t2) at (2.0, -2.9) {f1};
\draw[arr] (s1) -- (t1) node[elabel, midway] {read};
\draw[arr] (s1.north) .. controls (0, 0.05) and (2.0, 0.05) .. (t1.north)
node[elabel, pos=0.5] {open};
\draw[ver] (t1) -- (t2) node[elabel, midway] {version};
\draw[arr] (t2.west) .. controls (0.6, -2.9) and (0, -2.55) .. (s1.south)
node[elabel, pos=0.45] {rename};
\end{scope}
\begin{scope}[xshift=6.7cm]
\node[title] at (1.0, 0.45) {POI};
\node[proc] (o1) at (0, -1.45) {p1};
\node[file] (u1) at (2.0, -1.45) {f1};
\draw[arr] (o1) -- (u1) node[elabel, midway] {read};
\draw[arr] (o1.north) .. controls (0, -0.2) and (2.0, -0.2) .. (u1.north)
node[elabel, pos=0.5] {open};
\draw[arr] (u1.south) .. controls (2.0, -2.75) and (0, -2.75) .. (o1.south)
node[elabel, pos=0.5] {rename};
\end{scope}
\draw[semithick, black!60] (2.68, 0.75) -- (2.68, -3.25);
\draw[semithick, black!60] (6.03, 0.75) -- (6.03, -3.25);
\end{tikzpicture}}
\caption{Illustrative example of the three state versioning approaches: Exhaustive State Versioning (ESV), Selective State Versioning (SSV), and Persistent Object Identity (POI).}
\Description{Three graphs of a process p1 that opens, reads, and renames a file f1.
ESV: each operation versions both p1 and f1, giving two chains of three nodes linked by version edges; open and read go from p1 to f1, and rename from the last f1 to the last p1.
SSV: open and read go from a single p1 to f1; only the rename, which changes f1's path, creates a new version of f1 (a version edge), whose rename edge reaches p1.
POI: p1 and f1 stay single nodes; open and read go from p1 to f1, and rename from f1 back to p1, forming a cycle.}
\label{fig:cyclic-model-approach}
\end{figure}
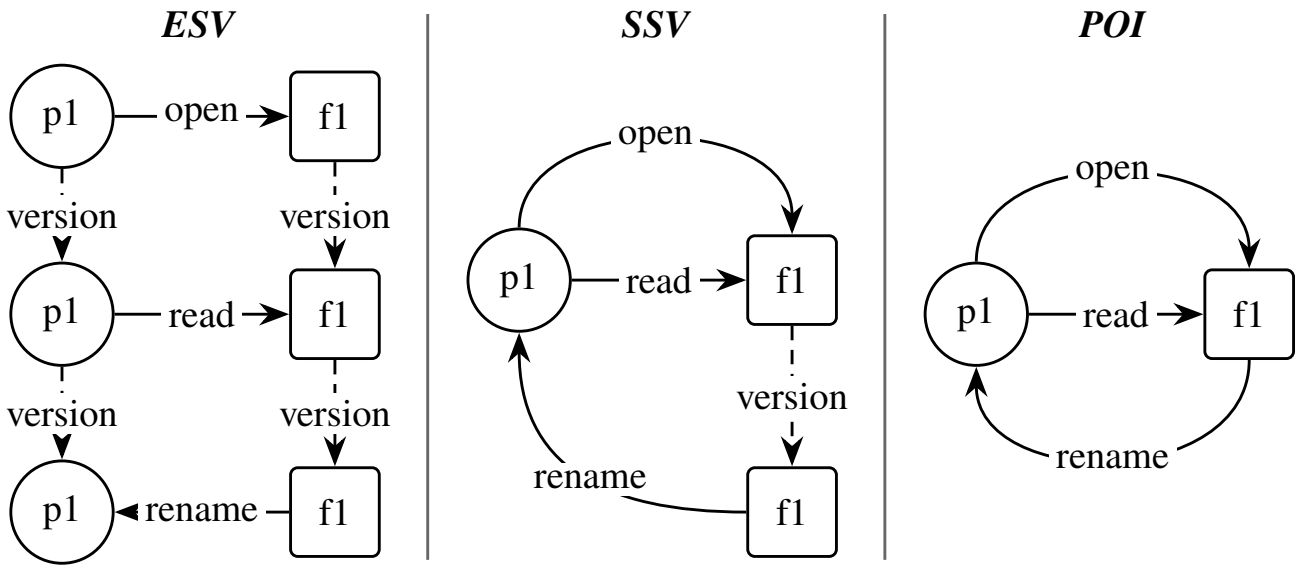

Fig.~\ref{fig:cyclic-model-approach} illustrates the three state versioning approaches: ESV creates a copy of ``p1'' and ``f1'' on every operation, SSV only when an operation modifies a modeled attribute (here, renaming ``f1'' changes its path), and POI keeps their identity and updates them in place.

\begin{figure}[ht!]
\centering
\includegraphics[width=\linewidth]{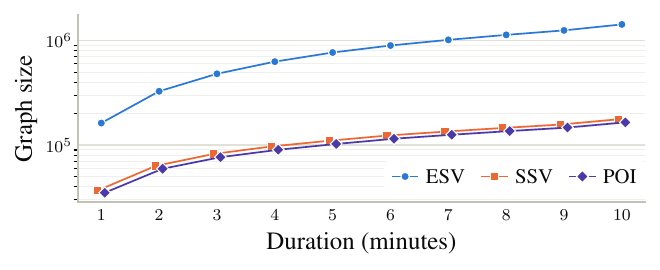}
\Description{Line chart (log scale) of graph size (nodes + edges) over 10 minutes, averaged over the 12 benign scenarios. ESV rises steeply to about 1.4 million records; SSV and POI grow an order of magnitude more slowly and nearly overlap, reaching about 177 and 165 thousand.}
\caption{Graph growth (nodes + edges) under the three state versioning approaches (ESV, SSV, and POI) averaged over the 12 benign scenarios.}
\label{fig:provenance_graphs_benign_scaling_results_in_size}
\end{figure}

Fig.~\ref{fig:provenance_graphs_benign_scaling_results_in_size} plots the graph growth each approach yields on the 12 benign scenarios (\S~\ref{sec:motivation_state}): ESV's graphs grow an order of magnitude faster than those of SSV and POI, which nearly overlap.

\FloatBarrier
\section{Dataset}
\label{sec:appendix_dataset}
Raw provenance graphs across \camflow, \provbpf, \conprov, \recap, and its three variants comprise 987 captures: 840 benign runs over 12 scenarios and 147 attack runs over 21 CVE exploits. The dataset is publicly available (see Appendix~\ref{sec:open_science}).

\FloatBarrier
\subsection{Benign Scenarios}
\label{sec:appendix_benign_workloads}

\begin{table}[ht!]
\caption{Benign activity of each scenario.}
\label{tab:benign_workloads}
\resizebox{\linewidth}{!}{
\begin{tabular}{c>{\raggedright\arraybackslash}p{12cm}}
\toprule
benign scenario&description of benign activity\\
\midrule
exiftool&reading and writing PPM/JPEG/TIFF/PNG images and their metadata, copying tags between files, exporting sidecar JSON/XMP\\
\midrule
ffmpeg&generating test videos, transcoding (mp4$\rightarrow$avi/mkv), sine-wave audio, HLS playlists, HTTP input, pipe I/O, \texttt{ffprobe} inspection\\
\midrule
ghostscript&creating PostScript/EPS files and rendering to PNG, PDF, JPEG, TIFF, and PPM through six devices, \texttt{-dSAFER} sandbox mode, PDF-to-image conversion\\
\midrule
graphicsmagick&creating SVG images with shapes, text, \texttt{xlink:href} attributes and gradients; \texttt{gm convert}/\texttt{composite}/\texttt{identify}/\texttt{mogrify}; multi-format input\\
\midrule
imagemagick&converting MVG/SVG/EPS to PNG/JPEG/GIF/PDF, \texttt{label:} and \texttt{caption:} rendering, delegate chains, batch resize/crop/composite\\
\midrule
opensmtpd&sending mail via \texttt{sendmail} and \texttt{swaks} with varied MAIL FROM formats, multiple recipients, MIME attachments and SMTP verb probing; queue and stats inspection, reading \texttt{/var/mail}, log review\\
\midrule
openssl&generating RSA/EC keys, CSRs, and self-signed certificates, \texttt{c\_rehash}, CA$\rightarrow$leaf chain verification, PEM$\rightarrow$DER/PKCS12 conversion\\
\midrule
pip&installing local Python packages, \texttt{pip download} from PyPI, requirements.txt, and \texttt{--target} installs, \texttt{pip hash} and \texttt{pip check}\\
\midrule
sudo&creating/deleting users, \texttt{visudo -c}, \texttt{sudoedit} with EDITOR, \texttt{su}, \texttt{sudo -l}/\texttt{-k}, integrity checks, \texttt{curl}+\texttt{python3} execution, service restarts\\
\midrule
tar&creating \texttt{.tar}/\texttt{.tar.gz} archives with nested paths and symlinks, extracting with \texttt{-C}/\texttt{--strip-components}, \texttt{--exclude}, \texttt{--diff}, incremental backups\\
\midrule
unrar&listing, integrity testing, extraction to target directories, overwrite modes, streaming output (\texttt{unrar p})\\
\midrule
unzip&listing, integrity testing, full and glob-filtered extraction, \texttt{-o}/\texttt{-n} overwrite modes, \texttt{zipinfo} inspection\\
\bottomrule
\end{tabular}}
\end{table}
\FloatBarrier

\subsection{Reproduced Vulnerabilities}
\label{sec:appendix_evaluation_cve}
From the Cage4Deno corpus we exclude CVE-2022-2566, whose vulnerable package we could not locate. Table~\ref{tab:cve-dataset} summarizes the 21 CVEs.

\begin{table}[ht!]
\centering
\small
\caption{CVE dataset summary.}
\label{tab:cve-dataset}
\resizebox{\linewidth}{!}{
\begin{tabular}{ccccc>{\raggedright\arraybackslash}p{1.9cm}}
\toprule
CVE & CVSSv3 & CWE(s) & impact & scenario & corpus \\
\midrule
2016-3714 & 8.4 (High) & 20 & code execution & imagemagick & ImageTragick, Cage4Deno \\
\midrule
2016-3715 & 5.5 (Medium) & 552 & file deletion & imagemagick & ImageTragick \\
\midrule
2016-3716 & 3.3 (Low) & 264 & file move & imagemagick & ImageTragick \\
\midrule
2016-3717 & 5.5 (Medium) & 200 &file read & imagemagick & ImageTragick \\
\midrule
2016-3718 & 5.5 (Medium) & 918 &SSRF & imagemagick & ImageTragick \\
\midrule
2016-1897 & 5.5 (Medium) & 200 &file read & ffmpeg & Cage4Deno \\
\midrule
2016-1898 & 5.5 (Medium) & 200 &file read & ffmpeg & Cage4Deno \\
\midrule
2019-12921 & 6.5 (Medium) & 77 &file read & graphicsmagick & Cage4Deno \\
\midrule
2016-6321 & 7.5 (High) & 22 & file overwrite & tar & Cage4Deno \\
\midrule
2021-3781 & 9.9 (Critical) & 78, 20 & code execution & ghostscript & Cage4Deno \\
\midrule
2021-22204 & 7.8 (High) & 94 & code execution & exiftool & Cage4Deno \\
\midrule
2022-0529 & 5.5 (Medium) & 787 & DoS, code execution & unzip & Cage4Deno \\
\midrule
2022-0530 & 5.5 (Medium) & n/a & DoS, code execution & unzip & Cage4Deno \\
\midrule
2022-1292 & 9.8 (Critical) & 78 & code execution & openssl & Cage4Deno \\
\midrule
2019-20916 & 7.5 (High) & 22 & file overwrite & pip & Cage4Deno \\
\midrule
2022-30333 & 7.5 (High) & 22 & file overwrite & unrar & Cage4Deno \\
\midrule
2020-29599 & 7.8 (High) & 91 & code execution & imagemagick & Cage4Deno \\
\midrule
2020-7247 & 9.8 (Critical) & 78, 755 & code execution & opensmtpd & -- \\
\midrule
2021-3156 & 7.8 (High) & 193 & LPE & sudo & -- \\
\midrule
2023-22809 & 7.8 (High) & 269 & LPE & sudo & -- \\
\midrule
2026-31431 & 7.8 (High) & 669 & LPE & sudo & -- \\
\bottomrule
\end{tabular}}
\end{table}

\FloatBarrier

\section{LSM Hook Categorization}
\label{sec:appendix_lsm_categorization}
This appendix lists every LSM hook considered when constructing our \textit{capture model} (\S~\ref{sec:recap}) and the stage at which each is sieved out; in Tables~\ref{tab:lsm_ipc}--\ref{tab:lsm_interfaces_prog}, hooks in black pass the first three stages, and Table~\ref{tab:our_capture_model} gives the 43 left after removing the 34 redundant ones.
Hooks in \textcolor{niceRed}{red} are excluded because the object they cover lies outside the set we model (\S~\ref{sec:modeled_nodes}), because the event carries no security-relevant causality between two modeled objects, or because their security relevance is marginal against a very high occurrence rate. Strike-through marks the non-portable hooks; underlined ones are the 13 hooks \recapextended adds back (\S~\ref{sec:ablation}).

\FloatBarrier
\subsection{Removal of LSM Hooks with Out-of-Scope Functionality}
\label{sec:appendix_lsm_categorization_out_of_scope_func}

\begin{table}[ht!]
\caption{LSM hooks with out-of-scope functionality.}
\label{tab:lsm_interfaces_simple}
\resizebox{\linewidth}{!}{
\begin{tabular}{c>{\raggedright\arraybackslash}p{9cm}}
\toprule
\makecell{functional\\scope} &LSM hooks\\
\midrule
\multirow{10}{*}{\makecell{LSM\\helpers}}& secid\_to\_secctx secctx\_to\_secid sk\_getsecid inode\_getsecctx inode\_setsecctx inode\_invalidate\_secctx ismaclabel release\_secctx inode\_notifysecctx xfrm\_decode\_session sk\_clone sock\_graft req\_classify\_flow socket\_getpeersec\_stream socket\_getpeersec\_dgram sctp\_sk\_clone fs\_context\_dup inet\_csk\_clone xfrm\_policy\_clone secmark\_relabel\_packet secmark\_refcount\_inc secmark\_refcount\_dec sb\_clone\_mnt\_opts key\_getsecurity kernel\_act\_as d\_instantiate task\_to\_inode dentry\_create\_files\_as dentry\_init inode\_init\_security inode\_init\_security\_anon sb\_eat\_lsm\_opts \st{getselfattr} \st{setselfattr} \st{inode\_get\_acl} \st{inode\_post\_set\_acl} \st{inode\_xattr\_skipcap} \st{inode\_remove\_acl} \st{inode\_post\_remove\_acl} \st{lsmprop\_to\_secctx} \st{ipc\_getlsmprop} \st{cred\_getlsmprop} \st{current\_getlsmprop\_subj} \st{task\_getlsmprop\_obj} \st{inode\_getlsmprop}\\
\midrule
\multirow{3}{*}{\makecell{observability}}&perf\_event\_alloc perf\_event\_open perf\_event\_read perf\_event\_write post\_notification watch\_key path\_notify audit\_rule\_init audit\_rule\_known audit\_rule\_match audit\_rule\_free bpf\_map \st{bpf\_map\_create} \st{bpf\_map\_free} \st{bpf\_token\_create} \st{bpf\_token\_capable} \st{bpf\_token\_cmd} \st{bpf\_token\_free}\\
\midrule
\makecell{blacklisted\\LSM hooks}&setprocattr getprocattr\\
\bottomrule
\end{tabular}}
\end{table}

\FloatBarrier
\subsection{Removal of Hooks Covering Out-of-Scope Objects and Events}
\label{sec:appendix_lsm_categorization_out_of_scope_obj_events}
Tables~\ref{tab:lsm_ipc}--\ref{tab:lsm_interfaces_prog} give, per in-scope functional category, the hooks passing this stage and, in \textcolor{niceRed}{red}, those we exclude. Rows group hooks by the kernel object they cover, and every exclusion follows criterion (a), (b), or (c) of \S~\ref{sec:modeled_edges}.

\begin{table}[!htp]
\caption{LSM hooks of the ``IPC'' scope.}
\label{tab:lsm_ipc}
\centering
\resizebox{\linewidth}{!}{
\begin{tabular}{>{\raggedright\arraybackslash}m{2.7cm}>{\raggedright\arraybackslash}m{7.8cm}}
\toprule
object & LSM hooks \\
\midrule
ipc\_permission &shm\_shmat shm\_alloc shm\_associate shm\_shmctl msg\_queue\_msgsnd msg\_queue\_msgrcv msg\_queue\_alloc msg\_queue\_associate msg\_queue\_msgctl ipc\_permission\\
\midrule
\textcolor{niceRed}{ipc\_permission (freeing)} & \textcolor{niceRed}{\exthook{shm\_free} \exthook{msg\_queue\_free}}\\
\midrule
\textcolor{niceRed}{msg} & \textcolor{niceRed}{msg\_msg\_free msg\_msg\_alloc}\\
\midrule
\textcolor{niceRed}{System~V semaphore}&\textcolor{niceRed}{sem\_free sem\_alloc sem\_associate sem\_semctl sem\_semop}\\
\midrule
\textcolor{niceRed}{binder} & \textcolor{niceRed}{binder\_set\_context\_mgr binder\_transfer\_file binder\_transaction binder\_transfer\_binder} \\
\bottomrule
\end{tabular}}
\end{table}
\begin{table}[!htp]
\caption{LSM hooks of the ``network'' scope.}
\label{tab:lsm_interfaces_net}
\centering
\resizebox{\linewidth}{!}{
\begin{tabular}{>{\raggedright\arraybackslash}m{2cm}>{\raggedright\arraybackslash}m{9cm}}
\toprule
object & LSM hooks\\
\midrule
socket & socket\_listen socket\_shutdown socket\_create socket\_post\_create socket\_socketpair socket\_accept socket\_sendmsg socket\_recvmsg\\
\midrule
address & socket\_bind socket\_connect\\
\midrule
\textcolor{niceRed}{socket (attributes)}&\textcolor{niceRed}{ socket\_getsockname socket\_getpeername socket\_getsockopt socket\_setsockopt}\\
\midrule
\textcolor{niceRed}{sock} & \textcolor{niceRed}{sk\_free inet\_conn\_request inet\_conn\_established unix\_may\_send sk\_alloc unix\_stream\_connect socket\_sock\_rcv\_skb}\\
\midrule
\textcolor{niceRed}{protocol-specific hooks} & \textcolor{niceRed}{ib\_endport\_manage\_subnet ib\_alloc ib\_pkey\_access xfrm\_policy\_free xfrm\_state\_free xfrm\_policy\_delete xfrm\_state\_delete xfrm\_policy\_alloc xfrm\_state\_alloc xfrm\_state\_alloc\_acquire xfrm\_policy\_lookup xfrm\_state\_pol\_flow\_match tun\_dev\_attach\_queue tun\_dev\_attach tun\_dev\_create tun\_dev\_alloc tun\_dev\_open sctp\_assoc\_request sctp\_bind\_connect netlink\_send \st{mptcp\_add\_subflow} \st{sctp\_assoc\_established}}\\
\bottomrule
\end{tabular}}
\end{table}
\begin{table}[!htp]
\caption{LSM hooks of the ``I/O operations'' scope.}
\label{tab:lsm_io}
\centering
\resizebox{\linewidth}{!}{
\begin{tabular}{>{\raggedright\arraybackslash}m{2cm}>{\raggedright\arraybackslash}m{9cm}}
\toprule
object & LSM hooks \\
\midrule
all file types &inode\_alloc inode\_rename path\_rename path\_chmod path\_chown file\_send\_sigiotask path\_truncate inode\_unlink path\_unlink kernel\_read\_file kernel\_post\_read\_file inode\_need\_killpriv inode\_killpriv \st{inode\_post\_setattr}
\st{file\_release} \st{inode\_set\_acl} \st{inode\_setintegrity} \st{file\_truncate} \st{inode\_post\_create\_tmpfile}
\\
\midrule
\textcolor{niceRed}{all file types (freeing)}&\textcolor{niceRed}{\exthook{inode\_free} \st{inode\_free\_rcu}}\\
\midrule
\textcolor{niceRed}{all file types (generic access)}&\textcolor{niceRed}{\exthook{inode\_permission}}\\
\midrule
\textcolor{niceRed}{all file types (hard link)}&\textcolor{niceRed}{inode\_link path\_link}\\
\midrule
all special files&inode\_mknod path\_mknod \st{path\_post\_mknod}\\
\midrule
regular file&inode\_create\\
\midrule
symlink & inode\_symlink path\_symlink inode\_readlink inode\_follow\_link\\
\midrule
directory & inode\_mkdir path\_mkdir inode\_rmdir path\_rmdir\\
\midrule
device & file\_ioctl \st{bdev\_free} \st{bdev\_setintegrity} \st{bdev\_alloc} \st{file\_ioctl\_compat}\\
\midrule
\textcolor{niceRed}{inode attributes}&\textcolor{niceRed}{\exthook{inode\_setattr} \exthook{inode\_getattr}}\\
\midrule
\textcolor{niceRed}{inode extended attributes (access-control labels)}&\textcolor{niceRed}{\exthook{inode\_setxattr} inode\_post\_setxattr \exthook{inode\_removexattr} \exthook{inode\_getxattr} \exthook{inode\_listxattr} inode\_setsecurity inode\_listsecurity inode\_getsecurity inode\_copy\_up\_xattr \st{inode\_post\_removexattr}}\\
\midrule
\textcolor{niceRed}{open file}&file\_open file\_receive \textcolor{niceRed}{file\_free \exthook{file\_permission} file\_set\_fowner \st{inode\_file\_setattr} \st{inode\_file\_getattr} file\_lock file\_fcntl file\_alloc \st{file\_post\_open}}\\
\midrule
superblock & sb\_alloc sb\_mount sb\_mnt\_opts\_compat sb\_remount sb\_umount sb\_pivotroot sb\_set\_mnt\_opts sb\_kern\_mount sb\_show\_options sb\_statfs quotactl quota\_on move\_mount path\_chroot
\st{fs\_context\_submount} \st{initramfs\_populated}\\
\midrule
\textcolor{niceRed}{superblock (freeing)}&\textcolor{niceRed}{\exthook{sb\_free} sb\_delete}\\
\midrule
\textcolor{niceRed}{mount options}&\textcolor{niceRed}{sb\_free\_mnt\_opts}\\
\midrule
\textcolor{niceRed}{filesystem}&\textcolor{niceRed}{kernfs\_init fs\_context\_parse\_param}\\
\bottomrule
\end{tabular}}
\end{table}
\begin{table}[!htp]
\caption{LSM hooks of the ``kernel extension'' scope.}
\label{tab:lsm_kernel_extension}
\centering
\resizebox{\linewidth}{!}{
\begin{tabular}{>{\raggedright\arraybackslash}m{2.7cm}>{\raggedright\arraybackslash}m{7.8cm}}
\toprule
object & LSM hooks \\
\midrule
kernel extension &kernel\_module\_request bpf bpf\_prog \st{bpf\_prog\_load}\\
\midrule
\textcolor{niceRed}{kernel extension (freeing)}&\textcolor{niceRed}{\st{bpf\_prog\_free}}\\
\bottomrule
\end{tabular}}
\end{table}
\begin{table}[!htp]
\caption{LSM hooks of the ``task'' scope.}
\label{tab:lsm_interfaces_prog}
\resizebox{\linewidth}{!}{
\centering
\begin{tabular}{>{\raggedright\arraybackslash}m{2.7cm}>{\raggedright\arraybackslash}m{7.8cm}}
\toprule
object & LSM hooks \\
\midrule
task &bprm\_creds\_for\_exec bprm\_creds\_from\_file bprm\_check bprm\_committing\_creds bprm\_committed\_creds

ptrace\_access\_check ptrace\_traceme

task\_fix\_setuid task\_fix\_setgid
capset \st{userns\_create} \st{task\_fix\_setgroups}

task\_prctl task\_kill task\_alloc
\\
\midrule
\textcolor{niceRed}{task (freeing)}&\textcolor{niceRed}{\exthook{task\_free}}\\
\midrule
\textcolor{niceRed}{task (process groups)} &\textcolor{niceRed}{task\_setpgid}\\
\midrule
\textcolor{niceRed}{credential object} &\textcolor{niceRed}{cred\_free cred\_transfer cred\_prepare cred\_alloc\_blank kernel\_create\_files\_as inode\_copy\_up cred\_getsecid \st{uring\_override\_creds} \st{uring\_sqpoll} \st{uring\_cmd} \st{uring\_allowed}}\\
\midrule
\textcolor{niceRed}{task (reading credentials)} &\textcolor{niceRed}{capable capget task\_getsid task\_getpgid}\\
\midrule
\textcolor{niceRed}{task (resource limits)}&\textcolor{niceRed}{task\_setrlimit task\_prlimit}\\
\midrule
\textcolor{niceRed}{task (scheduling)}&\textcolor{niceRed}{task\_setnice task\_setioprio task\_getioprio task\_getscheduler task\_setscheduler}\\
\midrule
\textcolor{niceRed}{message ring} &\textcolor{niceRed}{syslog}\\
\midrule
\textcolor{niceRed}{key} &\textcolor{niceRed}{key\_alloc key\_permission \st{key\_post\_create\_or\_update}}\\
\midrule
\textcolor{niceRed}{data} &\textcolor{niceRed}{kernel\_load\_data kernel\_post\_load\_data}\\
\midrule
\textcolor{niceRed}{memory address} & \textcolor{niceRed}{file\_mprotect mmap\_addr mmap\_file vm\_enough\_memory task\_movememory}\\
\midrule
\textcolor{niceRed}{machine}&\textcolor{niceRed}{settime locked\_down}\\
\bottomrule
\end{tabular}}
\end{table}

\FloatBarrier
\subsection{Resulting \textit{Capture Model}}
\label{sec:appendix_lsm_categorization_capture_model}
The sieve leaves the 43 LSM hooks forming \recap's \textit{capture model} (Table~\ref{tab:our_capture_model}), with the kernel objects each hook concerns.

\begin{table}[ht!]
\centering
\caption{\protect\recap's \textit{capture model}.}
\label{tab:our_capture_model}
\resizebox{\linewidth}{!}{
\begin{tabular}{l>{\raggedright\arraybackslash}p{2.5cm}l*{9}{c}}
\toprule
\multicolumn{2}{c}{LSM hook}
& \rotatebox[origin=c]{75}{task}
& \rotatebox[origin=c]{75}{regular file}
& \rotatebox[origin=c]{75}{symlink}
& \rotatebox[origin=c]{75}{directory}
& \rotatebox[origin=c]{75}{device}
& \rotatebox[origin=c]{75}{named pipe}
& \rotatebox[origin=c]{75}{socket}
& \rotatebox[origin=c]{75}{superblock}
& \rotatebox[origin=c]{75}{ipc\_permission}
& \rotatebox[origin=c]{75}{address}
\\
\midrule
bpf\_&prog&\cmark\\
\midrule
bprm\_&committed\_creds&\cmark&\cmark\\
\midrule
&capset&\cmark\\
\midrule
\multirow{2}{*}{file\_}&send\_sigiotask&\cmark\\
\cmidrule(lr){2-12}
& open receive&\cmark&\cmark&\cmark&\cmark&\cmark&\cmark&\cmark\\
\midrule
inode\_&alloc readlink&\cmark&\cmark&\cmark&\cmark&\cmark&\cmark&\cmark\\
\midrule
ipc\_&permission&\cmark&&&&&&&&\cmark\\
\midrule
kernel\_&module\_request&\cmark\\
\midrule
& move\_mount&\cmark&&&&&&&\cmark\\
\midrule
msg\_queue\_& alloc msgrcv msgsnd&\cmark&&&&&&&&\cmark\\
\midrule
\multirow{2}{*}{path\_}&chmod chown chroot truncate unlink rename&\cmark&\cmark&\cmark&\cmark&\cmark&\cmark&\cmark\\
\midrule
ptrace\_&access\_check traceme&\cmark\\
\midrule
&quotactl quota\_on&\cmark&&&&&&&\cmark\\
\midrule
\multirow{3}{*}{sb\_}&mnt\_opts\_compat mount pivotroot set\_mnt\_opts statfs umount&\cmark&&&&&&&\cmark\\
\midrule
shm\_&alloc&\cmark&&&&&&&&\cmark\\
\midrule
\multirow{3}{*}{socket\_}&recvmsg sendmsg listen shutdown accept&\cmark&&&&&&\cmark\\
\cmidrule(lr){2-12}
&bind connect&\cmark&&&&&&\cmark&&&\cmark\\
\midrule
\multirow{2}{*}{task\_}&alloc fix\_setgid fix\_setuid kill prctl&\cmark\\
\bottomrule
\end{tabular}}
\end{table}

\FloatBarrier

\section{MITRE ATT\&CK Coverage}
\label{sec:appendix_mitre}
\begin{figure}[ht!]
\centering
\includegraphics[width=.9\linewidth]{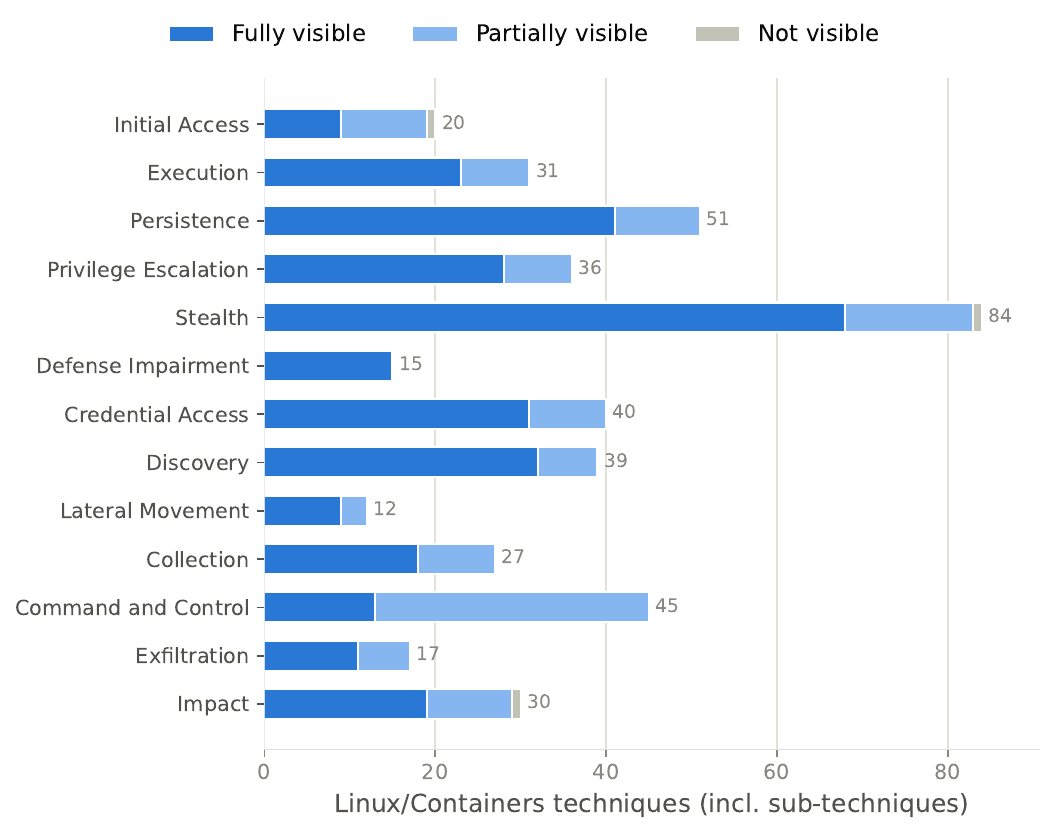}
\caption{\protect\recap's visibility over the MITRE ATT\&CK~v19.1 Enterprise techniques and sub-techniques of the Linux and Containers platforms, per tactic.}
\label{fig:mitre_coverage}
\Description{Horizontal stacked bars, one per ATT\&CK tactic, counting the Linux and Containers techniques (incl. sub-techniques) that RECAP makes fully, partially, or not visible.
Totals: Stealth 84, Persistence 51, Command and Control 45, Credential Access 40, Discovery 39, Privilege Escalation 36, Execution 31, Impact 30, Collection 27, Initial Access 20, Exfiltration 17, Defense Impairment 15, and Lateral Movement 12.
Fully visible techniques dominate every tactic except Command and Control (mostly partial) and Initial Access (about even); Defense Impairment is entirely fully visible. Only Initial Access, Stealth, and Impact have a not-visible technique, one each.}
\end{figure}

Fig.~\ref{fig:mitre_coverage} details \recap's visibility per tactic.

\FloatBarrier

\FloatBarrier

\section{Evaluating the Provenance Graphs}
\FloatBarrier
\subsection{Graph Size}
\label{sec:appendix_eval_graph_size}
\begin{figure}[ht!]
\centering
\includegraphics[width=\linewidth]{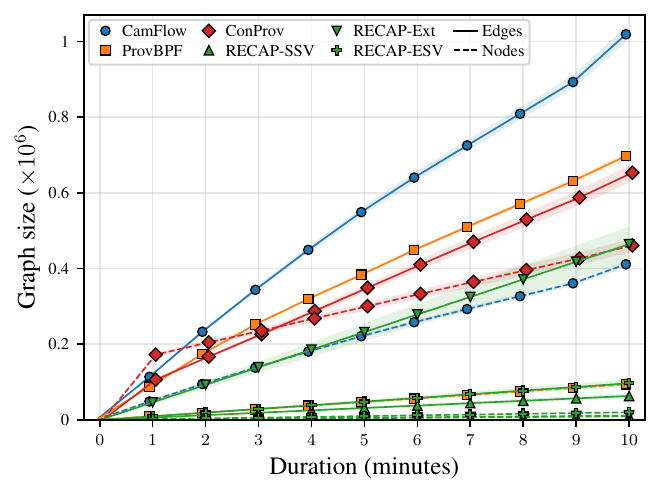}
\caption{Provenance graph growth over 10 minutes, as edges (solid) and nodes (dashed), averaged over the 12 benign scenarios, with \protect\recapextended and \protect\recapesv. Sizes other than \protect\recapssv's are lower bounds, as these \textit{systems} lose records. For readability, we omit \protect\recappoi, which is only slightly smaller than \protect\recapssv, with a similar edge and node count growth over time.}
\Description{Line plot of cumulative edges (solid) and nodes (dashed) over 10 minutes for CamFlow, ProvBPF, ConProv, RECAP-SSV, RECAP-Ext, and RECAP-ESV.
CamFlow reaches about 1 million edges and 0.41 million nodes; ProvBPF and ConProv about 0.7 and 0.65 million edges; ConProv's nodes jump to 0.17 million in the first minute and reach 0.46 million.
RECAP-Ext reaches 0.46 million edges, with nodes near RECAP-SSV's; RECAP-ESV reaches 0.1 million edges, and RECAP-SSV the fewest, 0.06 million.}
\label{fig:provenance_graph_growth}
\end{figure}

Fig.~\ref{fig:provenance_graph_growth} details how the nodes and edges of each \textit{system}'s graphs grow over the 10 minutes of the benign scenarios (\S~\ref{sec:eval_graph_size}).

\FloatBarrier
\subsection{PIDS}
\label{sec:appendix_eval_pids}

\begin{figure}[ht!]
\centering
\includegraphics[width=.96\columnwidth]{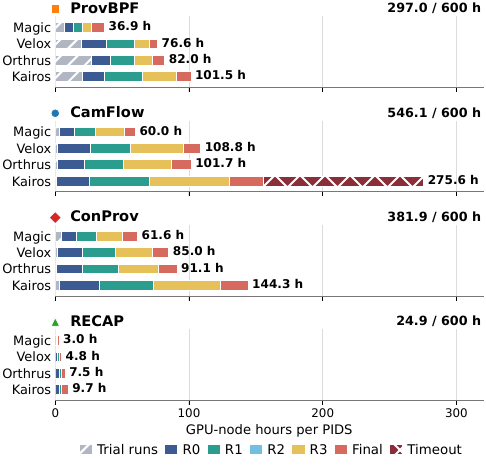}
\caption{HPO compute by phase and PIDS, in GPU-hours.}
\Description{Four stacked bar charts, one per capture system, of the GPU-hours each PIDS (Magic, Velox, Orthrus, Kairos) consumes in trial runs, HPO rounds R0 to R3, the final run, and timeouts, out of a 600-hour budget.
ProvBPF totals 297.0 hours (Magic 36.9, Velox 76.6, Orthrus 82.0, Kairos 101.5); CamFlow 546.1 (60.0, 108.8, 101.7, and 275.6, about 120 of which are a Kairos timeout); ConProv 381.9 (61.6, 85.0, 91.1, 144.3); and RECAP 24.9 (3.0, 4.8, 7.5, 9.7).}
\label{fig:hpo-comprehensive-compute}
\end{figure}

Fig.~\ref{fig:hpo-comprehensive-compute} reports HPO compute, including trial runs and timeouts. \camflow is the computational bottleneck among the compared \textit{capture systems}, consuming 546.1 GPU-hours compared with 297.0 for \provbpf and 381.9 for \conprov. Its higher cost determines the $8 \rightarrow 4 \rightarrow 3$ HPO schedule shared by all \textit{systems}. In contrast, \recap consumes only 24.9 GPU-hours.

\begin{table}[ht!]
  \centering
  \footnotesize
  \caption{Detection metrics; higher is better, colors normalized per metric.}
  \label{tab:pids-non-adp-common-hpo}
  \setlength{\tabcolsep}{2.5pt}
  \setlength{\fboxsep}{1.2pt}
  \newcommand{\metriccell}[2]{\colorbox[HTML]{#1}{\strut #2}}
  \begin{tabular}{@{}clcccc@{}}
    \toprule
    & \textit{capture system} & \textsc{Magic} & \textsc{Velox} & \textsc{Orthrus} & \textsc{Kairos} \\
    \midrule
    \multirow{4}{*}{\rotatebox[origin=c]{90}{AUC}}
    & \camflow & \metriccell{EBF3F9}{0.41327} & \metriccell{9CC3DF}{0.56928} & \metriccell{94BEDD}{0.58343} & \metriccell{A9CBE4}{0.54231} \\
    & \provbpf & \metriccell{9BC2DF}{0.57086} & \metriccell{A8CAE3}{0.54528} & \metriccell{ADCDE5}{0.53580} & \metriccell{C0D9EB}{0.49708} \\
    & \conprov & \metriccell{FFFFFF}{0.37441} & \metriccell{88B7D9}{0.60705} & \metriccell{8DBADB}{0.59732} & \metriccell{80B2D6}{0.62426} \\
    & \recap & \metriccell{BAD5E9}{0.51022} & \metriccell{3182BD}{0.77830} & \metriccell{8DBADA}{0.59826} & \metriccell{73AAD2}{0.64858} \\
    \midrule
    \multirow{4}{*}{\rotatebox[origin=c]{90}{AP}}
    & \camflow & \metriccell{FFFFFF}{0.00367} & \metriccell{FEFFFF}{0.00578} & \metriccell{FEFEFF}{0.00674} & \metriccell{FEFEFF}{0.00639} \\
    & \provbpf & \metriccell{FCFDFE}{0.01251} & \metriccell{FAFCFD}{0.01705} & \metriccell{FBFDFE}{0.01338} & \metriccell{FBFCFE}{0.01520} \\
    & \conprov & \metriccell{FEFEFF}{0.00677} & \metriccell{FBFDFE}{0.01344} & \metriccell{FCFDFE}{0.01240} & \metriccell{FBFCFE}{0.01536} \\
    & \recap & \metriccell{B0CFE6}{0.20919} & \metriccell{3182BD}{0.53976} & \metriccell{7CB0D5}{0.34371} & \metriccell{80B2D6}{0.33524} \\
    \midrule
    \multirow{4}{*}{\rotatebox[origin=c]{90}{precision}}
    & \camflow & \metriccell{FEFFFF}{0.00352} & \metriccell{FFFFFF}{0.00000} & \metriccell{FFFFFF}{0.00000} & \metriccell{FFFFFF}{0.00000} \\
    & \provbpf & \metriccell{FDFDFE}{0.01207} & \metriccell{FFFFFF}{0.00000} & \metriccell{FFFFFF}{0.00000} & \metriccell{3786BF}{0.97143} \\
    & \conprov & \metriccell{FEFEFF}{0.00561} & \metriccell{FFFFFF}{0.00000} & \metriccell{FFFFFF}{0.00000} & \metriccell{FFFFFF}{0.00000} \\
    & \recap & \metriccell{D9E8F3}{0.18461} & \metriccell{98C0DE}{0.50000} & \metriccell{3182BD}{1.00000} & \metriccell{FFFFFF}{0.00000} \\
    \midrule
    \multirow{4}{*}{\rotatebox[origin=c]{90}{recall}}
    & \camflow & \metriccell{79AED4}{0.41047} & \metriccell{FFFFFF}{0.00000} & \metriccell{FFFFFF}{0.00000} & \metriccell{FFFFFF}{0.00000} \\
    & \provbpf & \metriccell{80B2D6}{0.39028} & \metriccell{FFFFFF}{0.00000} & \metriccell{FFFFFF}{0.00000} & \metriccell{FEFFFF}{0.00171} \\
    & \conprov & \metriccell{9DC3DF}{0.30207} & \metriccell{FFFFFF}{0.00000} & \metriccell{FFFFFF}{0.00000} & \metriccell{FFFFFF}{0.00000} \\
    & \recap & \metriccell{3182BD}{0.63258} & \metriccell{FFFFFF}{0.00001} & \metriccell{FFFFFF}{0.00005} & \metriccell{FFFFFF}{0.00000} \\
    \midrule
    \multirow{4}{*}{\rotatebox[origin=c]{90}{F1}}
    & \camflow & \metriccell{FAFCFD}{0.00697} & \metriccell{FFFFFF}{0.00000} & \metriccell{FFFFFF}{0.00000} & \metriccell{FFFFFF}{0.00000} \\
    & \provbpf & \metriccell{EEF5FA}{0.02342} & \metriccell{FFFFFF}{0.00000} & \metriccell{FFFFFF}{0.00000} & \metriccell{FDFEFE}{0.00342} \\
    & \conprov & \metriccell{F7FAFC}{0.01102} & \metriccell{FFFFFF}{0.00000} & \metriccell{FFFFFF}{0.00000} & \metriccell{FFFFFF}{0.00000} \\
    & \recap & \metriccell{3182BD}{0.28580} & \metriccell{FFFFFF}{0.00003} & \metriccell{FFFFFF}{0.00011} & \metriccell{FFFFFF}{0.00000} \\
    \bottomrule
  \end{tabular}
\end{table}

Table~\ref{tab:pids-non-adp-common-hpo} complements the ADP results with the remaining detection metrics. \recap achieves the highest average precision (AP) for all four PIDSs and the highest area under the ROC curve (AUC) for three of them; it also gives \textsc{Magic} the strongest recall and F1, while the recall and F1 of the other methods remain close to zero. Our evaluation focuses on comparing \textit{capture systems} and does not optimize the decision threshold. Selecting robust thresholds remains an open challenge in PIDS research~\cite{bilot2025sometimes}.

For the ablation in \S~\ref{sec:ablation_pids},
Table~\ref{tab:pids-ablation} gives the five-seed mean ADP and standard
deviation for each PIDS and capture variant shown in
Fig.~\ref{fig:pids-ablation-tradeoff}. The last row gives the average
across the four PIDSs and, in parentheses, its difference from \recapssv.

\begin{table}[t]
\centering
\caption{Detection performance by \protect\recap capture variant
(mean ADP $\pm$ SD over five seeds).}
\label{tab:pids-ablation}
\setlength{\tabcolsep}{2pt}
\newcommand{\sd}[1]{\textsubscript{\fontsize{6}{7}\selectfont\color{gray!40!black}\textpm#1}}
\begin{tabular*}{\columnwidth}{@{\extracolsep{\fill}}lcccc@{}}
\toprule
PIDS & \recapssv & \recapesv & \recappoi & \recapextended \\
\midrule
\textsc{Magic}   & \textbf{0.788}\sd{0.033} & 0.733\sd{0.151} & 0.776\sd{0.101} & 0.737\sd{0.083} \\
\textsc{Velox}   & 0.916\sd{0.023} & 0.841\sd{0.037} & \textbf{0.927}\sd{0.011} & 0.837\sd{0.025} \\
\textsc{Orthrus} & 0.862\sd{0.007} & 0.857\sd{0.036} & \textbf{0.881}\sd{0.030} & 0.829\sd{0.025} \\
\textsc{Kairos}  & 0.918\sd{0.014} & 0.919\sd{0.006} & \textbf{0.927}\sd{0.009} & 0.751\sd{0.032} \\
\midrule
avg. & 0.871 & 0.838\,{\footnotesize($-0.033$)} & 0.878\,{\footnotesize($+0.007$)} & 0.789\,{\footnotesize($-0.082$)} \\
\bottomrule
\end{tabular*}
\end{table}

\FloatBarrier
\subsection{Forensics}
\label{sec:appendix_eval_forensics}
Table~\ref{tab:forensics_failures} details, per \textit{capture system}, the signatures failing to identify their CVE (\S~\ref{sec:eval_sec_forensics}), grouped by root cause.
\recap's variants keep its signatures, but restate 10 (\recapesv), 20 (\recapextended), and 1 (\recappoi) of its 21 queries for their graph shape.

\begin{table}[ht!]
\footnotesize
\caption{Signatures failing to identify their CVE, by \textit{capture system}. Cause: unsound graph, violating the given property (S1--S3), or uncovered object or event. Targets are given in Table~\ref{tab:cve-dataset}. No signature matches benign activity.}
\label{tab:forensics_failures}
\setlength{\tabcolsep}{3pt}
\renewcommand{\arraystretch}{1.1}
\begin{tabular}{@{}>{\raggedright\arraybackslash}p{0.75cm} >{\raggedright\arraybackslash}p{\dimexpr\linewidth-0.75cm-3.15cm-4\tabcolsep\relax} >{\raggedright\arraybackslash}p{3.15cm}@{}}
\toprule
cause&reason&CVEs\\
\midrule
\multicolumn{3}{@{}l}{\camflow (14 of 21 fail)}\\
S3&spawned exploit's records dropped&2016-3714, 2021-3781, 2021-22204\\
S1,\,S3&\textit{argv} orphaned, execs dropped&2016-1898, 2016-6321, 2021-3156, 2026-31431\\
S1,\,S3&path orphaned, no file node&2016-3716, 2016-3718, 2019-20916\\
S3&read resolves to unknown entity&2016-3717\\
S1&read captured, task unnameable&2016-1897\\
event&\texttt{task\_kill} hooked, unimplemented&2022-0529\\
event&\texttt{SIGSEGV} raised by the kernel itself&2022-0530\\
\midrule
\multicolumn{3}{@{}l}{\provbpf (21 of 21 fail)}\\
S1&no exec name&2016-3714, 2020-7247, 2020-29599, 2021-3781, 2021-22204, 2022-1292, 2026-31431\\
S1&no exec or file name&2016-1897, 2016-3717, 2016-6321, 2019-12921, 2022-30333\\
S1&file name absent&2016-3716, 2016-3718, 2023-22809\\
S1&file names reduced to basenames&2019-20916\\
S3&delete unattributed&2016-3715\\
object&no \textit{argv} recorded&2016-1898, 2021-3156\\
event&no signal relation&2022-0529, 2022-0530\\
\midrule
\multicolumn{3}{@{}l}{\conprov (13 of 21 fail)}\\
S1,\,S3&coder open dropped, path absent&2016-3716, 2016-3718\\
S3&coder load dropped; matching the read alone yields false positives&2016-3717\\
S3&exploit's records dropped&2019-12921, 2021-3781, 2023-22809\\
S2&shell writes attributed to pip&2019-20916\\
object&no \textit{argv} recorded&2016-1898, 2021-3156\\
event&no delete relation&2016-3715\\
event&write to \texttt{/etc} not attributable&2016-6321\\
event&no signal relation&2022-0529, 2022-0530\\
\midrule
\multicolumn{3}{@{}l}{\recapssv, \recapesv, \recapextended, and \recappoi (1 of 21 fail each)}\\
event&\texttt{SIGSEGV} raised by the kernel itself&2022-0530\\
\bottomrule
\end{tabular}
\end{table}

\end{document}